\documentclass[pdflatex]{sn-jnl}% Math and Physical Sciences

\usepackage[utf8]{inputenc}
\usepackage[T1]{fontenc}
\usepackage[english]{babel}
\usepackage{lmodern}
\usepackage{graphicx}
\usepackage{multirow}
\usepackage{amsmath,amssymb,amsfonts,amsthm,mathtools,bm}
\usepackage[mathscr]{eucal}
\usepackage[title]{appendix}
\usepackage{xcolor}
\usepackage{textcomp}
\usepackage{manyfoot}
\usepackage{booktabs}
\usepackage{braket}
\usepackage{enumitem}
\usepackage[numbers,sort&compress]{natbib}
\usepackage{hyperref}

\theoremstyle{thmstyleone}
\newtheorem{theorem}{Theorem}

\newtheorem{corollary}{Corollary}

\theoremstyle{thmstyletwo}

\newtheorem{remark}{Remark}

\theoremstyle{thmstylethree}
\newtheorem{definition}{Definition}

\DeclareMathOperator{\tr}{Tr}
\DeclareMathOperator{\Ent}{Ent}
\DeclareMathOperator{\Sym}{Sym}

\newcommand{\norm}[1]{\left\lVert#1\right\rVert}
\newcommand{\ketbra}[2]{\ket{#1}\bra{#2}}
\newcommand{\E}{\mathbb{E}}
\newcommand{\F}{\mathbb{F}}
\newcommand{\I}{\mathbb{I}}
\providecommand{\doi}[1]{\url{https://doi.org/#1}}

\hypersetup{
    colorlinks=true,
    linkcolor=blue,
    citecolor=blue,
    filecolor=magenta,
    urlcolor=blue,
    pdftitle={High-Capacity Multi-Copy Quantum Key Distribution via Hypercontractive Complexity Games}
}

\begin{document}

\title{High-Capacity Multi-Copy Quantum Key Distribution via Hypercontractive Complexity Games}

\author*[1]{Nilesh Vyas}
\email{nilesh.vyas@airbus.com}

\affil*[1]{
Airbus Central R\&T,
Taufkirchen, 82024 Germany
}

\abstract{
We introduce the Information-Reconciled Khot--Vishnoi Quantum
Computational Timelock protocol, which encodes an $n$-ary raw-key
symbol in $m$ identically prepared photons across $n$ optical modes.
The model delays Eve's access to the measurement coset and restricts
her effective quantum storage. We apply Boolean hypercontractivity
directly to the likelihoods of arbitrary pre-disclosure joint
measurements on the $m$ photons. This bounds Eve's guessing probability
and conditional mutual information once she learns the coset. Within
this model, we prove composable finite-key secrecy against coherent
attacks that act jointly on all emitted rounds before any coset is
disclosed. The key length accounts for adversarial round selection
and public transcript leakage. With non-binary Slepian--Wolf
reconciliation, we derive asymptotic key-rate bounds
for independent and identically distributed attacks across rounds in
the ideal reference model, allowing joint measurements within a round.
At 50~km with ideal readout and independent erasures, single-photon
blocks in 128 and 1024 modes give lower bounds of 0.327 and 0.585 secret
bits per emitted block, respectively. A second photon in 1024 modes
raises the bound to 0.641, a gain of 9.5\%. With observation-dependent
acceptance, the single-photon bound in 1024 modes is 0.065 bits per
emitted block at acceptance probability 0.09 and achievable
reconciliation leakage of 0.731 bits per accepted symbol.
}


\maketitle

\section{Introduction}
\label{sec:introduction}

Quantum key distribution (QKD) can provide information-theoretic
security under stated device and channel assumptions \cite{BENNETT20147}.
Multi-photon pulses can expose weak-coherent-pulse implementations
to photon-number-splitting attacks \cite{PNS}. Decoy-state methods
allow Alice and Bob to estimate the single-photon contribution
\cite{decoy}. The secret-key capacity per optical mode of a direct
pure-loss link decreases with channel transmittance \cite{NPJ16,PLOB}.
Twin-field QKD uses interference at an intermediate relay to improve
the rate--loss scaling and requires control of the relative optical
phase \cite{Lucamarini_2018}.

We study the use of repeated copies on a lossy optical link in the
Quantum Computational Timelock (QCT) model. Alice sends Bob an
encrypted description of his measurement basis, which he decrypts
before the optical block arrives. Eve learns the basis after a protected
interval, and the model restricts her effective quantum storage across
that interval \cite{vyas2020,vyas:tel,HMQCT}. She may keep classical
measurement records and process them with unrestricted computation
after disclosure. The goal is everlasting secrecy of the final key
under these delayed-access and storage assumptions \cite{everlasting}.

Hidden Matching QCT (HM-QCT) establishes security for a range of copy
numbers against independent and identically distributed (i.i.d.) attacks
across rounds, with joint processing permitted within each round \cite{HMQCT}.
For QCT based on mutually unbiased bases (MUB-QCT), the multi-signal
i.i.d.\ rate assumes non-adaptive product measurements within each
round and entropy-preserving acceptance \cite{vyas2020}. For a single
receiver, each protocol yields one binary raw-key symbol per accepted
logical block, even when the transmitted state spans many optical
modes. This motivates asking whether a larger raw alphabet can improve
the secret-key rate per emitted block when multiple copies are transmitted.

\subsection{IR-KV-QCT Protocol}
We introduce the Information-Reconciled Khot--Vishnoi Quantum
Computational Timelock (IR-KV-QCT) protocol. It adapts the phase-state
bases of the Khot--Vishnoi (KV) nonlocal game \cite{khot2013,Buhrman_2012}
to encode an $n$-ary raw-key symbol in an optical block of $m$
identically prepared photons. Each accepted block carries up to
$\log_2 n$ bits of raw-symbol entropy. Alice and Bob correct symbol
errors with non-binary Slepian--Wolf reconciliation over $\F_n$ using
rate-adaptive low-density parity-check codes
\cite{slepian1973noiseless,ldpc,Mueller2024}.

\begin{itemize}[leftmargin=1.5em,itemsep=3pt]
    \item \textbf{Information bounds for joint multi-copy measurements.}
    Theorem~\ref{thm:main_security_bound} applies Boolean
    hypercontractivity to outcome likelihoods to bound Eve's
    post-disclosure guessing probability and conditional mutual
    information for any joint measurement on the $m$ photons before
    disclosure \cite{Bonami1970,Beckner1975InequalitiesIF}. Before
    selection, the mutual-information bound grows linearly with $m$ at
    fixed noise up to its cap of $\log_2 n$
    (Eq.~\eqref{eq:information_bound}).

    \item \textbf{Composable finite-key secrecy against coherent attacks within QCT.}
    Theorem~\ref{thm:selection} allows Eve to process all emitted
    rounds jointly before any coset is disclosed. The finite-key length
    in Section~\ref{finiteKA} accounts for adversarial round selection
    and public transcript leakage. The secrecy budget includes the
    errors for delayed-access simulation and storage replacement over
    the entire execution.

    \item \textbf{Asymptotic rates for two acceptance models.}
    The rates in the ideal reference model assume i.i.d.\ attacks
    across rounds and permit joint measurements within each round.
    Equations~\eqref{eq:asymp_rate_fraction} and
    \eqref{eq:selected_iid_rate} cover independent erasures and
    observation-dependent acceptance, respectively. Both use a
    reconciliation leakage budget achievable on the accepted source.
    For fixed encoding noise, Eq.~\eqref{eq:copy_condition} gives the
    copy-number condition for a positive independent-erasure rate.
\end{itemize}

\subsection{Protocol Sketch}
The IR-KV-QCT protocol operates via a prepare-and-measure sequence. Alice samples a uniformly random coset $X=u\oplus H$, chooses a vector $a\in X$, and prepares the $n$-dimensional phase state $\ket{\psi_a}$. She independently samples a Bernoulli noise string $z$ to define the target vector $b^*=a\oplus z$ and Bob's measurement coset $Y=X\oplus z$.

Alice sends Bob the encrypted description of $Y$. Bob decrypts
it and configures his receiver before the optical block arrives.
Alice sends $m$ photons in the same $n$-mode phase state. Bob
records the detected output modes and, if his detectors resolve
photon number, the count in each mode.

After the protected interval, Bob announces which rounds produced
a detection. Alice and Bob use a sample of these rounds to estimate
the symbol error rate. Alice sends syndrome information for the
retained symbols, and Bob uses it to correct his estimates. They
verify agreement and apply privacy amplification with a fresh
independent seed.

\subsection{Structure of the Paper}
Sections~\ref{sec:preliminaries} and \ref{sec:protocol} introduce the protocol and its Khot--Vishnoi encoding. Sections~\ref{sec:threat_model} and \ref{sec:security_proof} specify the attack model and prove the hypercontractive bounds. Section~\ref{sec:correctness} derives the receiver statistics used in the asymptotic and finite-key analysis of Section~\ref{sec:key_rate}. Sections~\ref{sec:performance} and \ref{sec:feasibility} present numerical benchmarks and discuss implementation requirements.
\section{Preliminaries}
\label{sec:preliminaries}

We formalize the mathematical notation, the Quantum Computational Timelock (QCT) security model, and the information-theoretic primitives underpinning the IR-KV-QCT protocol.

\subsection{Notation and Cryptographic Primitives}

Let $\mathcal{H}$ denote a finite-dimensional Hilbert space, $\mathcal{D}(\mathcal{H})$ the space of density operators (positive semidefinite operators with unit trace) acting on $\mathcal{H}$, and $\mathcal{L}(\mathcal{H})$ the space of linear operators. For an operator $A \in \mathcal{L}(\mathcal{H})$, the trace norm is $\norm{A}_1 = \tr[\sqrt{A^\dagger A}]$, and the trace distance between two quantum states $\rho, \sigma \in \mathcal{D}(\mathcal{H})$ is
\begin{equation}
D_{\mathrm{tr}}(\rho,\sigma) = \frac{1}{2}\norm{\rho-\sigma}_1.
\end{equation}
For two quantum channels $\Phi$ and $\Psi$ with the same input and output spaces, the diamond distance is half the diamond norm of their difference,
\begin{equation}
\norm{\Phi-\Psi}_\diamond
=\sup_{\omega}\norm{\big((\Phi-\Psi)\otimes\operatorname{id}_{\mathrm{anc}}\big)(\omega)}_1,
\end{equation}
where $\omega$ ranges over states of the channel input and an ancillary system with the same dimension as the input. This norm accounts for distinguishability with an entangled reference.

Classical random variables are denoted by capital letters (e.g., $X, Y, B$), and their specific realizations are denoted in lowercase ($x, y, b$). Uniform random sampling of an element $x$ from a finite set $S$ is written as $x \xleftarrow{\$} S$. Throughout this work, all logarithms are base two unless explicitly written as the natural logarithm $\ln$, which is used in the entropy functional $\Ent$ in Appendix~\ref{app:bonami_beckner}.

Let the Hilbert-space dimension be a power of two, $n = 2^k$. We index the $n$ optical modes by bit strings $x \in \F_2^k$ and define the Hadamard subgroup $H \subset \{0,1\}^n$ as
\begin{equation}
H = \{h_s : s \in \F_2^k\}, \qquad h_s(x) = s \cdot x \pmod 2.
\end{equation}
This subgroup contains $n$ elements and partitions the Boolean hypercube $G = \{0,1\}^n$ into $2^n/n$ distinct cosets. Bitwise addition modulo two on $G$ is denoted by $\oplus$, whereas algebraic operations on raw-key labels are performed over the finite field $\F_n$. For every coset $Y$, we fix a public representative $y(Y)$ and a public bijection
\begin{equation}
\iota_Y : Y \longrightarrow \F_n,
\end{equation}
distinguishing the binary vector $b^* \in Y$ from its field-valued raw-key symbol $B = \iota_Y(b^*) \in \F_n$ over an alphabet of size $n$.

From an adversary's perspective, the operational uncertainty of a classical variable $B$ given quantum side information $E$ is quantified by the conditional min-entropy,
\begin{equation}
H_{\min}(B|E) = -\log_2 P_{\mathrm{guess}}(B|E),
\end{equation}
where $P_{\mathrm{guess}}(B|E)$ is the optimal guessing probability \cite{KoenigRennerSchaffner2009}. For a subnormalized state, this probability is weighted by its trace. The smooth min-entropy $H_{\min}^{\epsilon}(B|E)$ maximizes the min-entropy over subnormalized states within purified distance $\epsilon$ \cite{TomamichelSchaffnerSmithRenner2011}. We also write
\begin{equation}
H_n(e) = h_2(e) + e\log_2(n-1),
\end{equation}
where $h_2(e)=-e\log_2 e-(1-e)\log_2(1-e)$ is the binary Shannon entropy. For uniform input to an $n$-ary symmetric channel with symbol error probability $e$, $H_n(e)$ is the conditional entropy of the input given the output. For a general hard-decision channel, it gives the Fano upper bound.

\subsection{The Quantum Computational Timelock (QCT) Security Model}
\label{QCTModel}

The QCT model makes two assumptions about Eve during the protected
interval, one concerning access to the encrypted measurement
description and the other concerning quantum storage.

\begin{definition}[Delayed-access encryption]
\label{time-lock}
Alice sends Bob an encrypted classical description of a quantum
measurement. Bob can decrypt the description before the quantum
signal arrives. Let $t_{\mathrm{comp}}$ denote the interval for
which the description is protected.

We assume that, within the stated computational bound, Eve's
access to the ciphertext can be simulated by giving her the
measurement description only at the end of this interval.
During the interval she may process the quantum signal and retain
classical data. After disclosure she may use the description and
all her retained information with unrestricted computation.
\end{definition}

The delayed-access assumption depends on the encryption scheme, Eve's computational resources, and the disclosure time \cite{vyas2020,TRE,Unr06}. Section~\ref{sec:threat_model} specifies the whole-execution simulation error required by the security proof.

\begin{definition}[Restricted effective quantum storage]
\label{full-decoherence}
Let $\Phi$ describe Eve's residual quantum storage channel through the protected interval, including all allowed encoding, control, and error-correction operations. Assume that
\begin{equation}
\label{decoherence}
\frac{1}{2}\norm{\Phi-\mathcal{F}}_{\diamond}\leq\delta,
\end{equation}
where
\begin{equation}
\mathcal{F}(\rho)=\tr(\rho)\tau_Q
\end{equation}
and $\tau_Q$ is a fixed density operator independent of the input. The diamond-norm bound applies in the presence of reference systems, including Eve's classical record. If the storage operations are controlled by her classical record, we assume the same bound uniformly for each value of that record.
\end{definition}

Complete depolarization corresponds to $\tau_Q=\I_Q/d_Q$. Relaxation to a fixed ground state is another replacement channel. Equation~\eqref{decoherence} constrains the effective residual quantum storage, including any error correction, while Eve retains her classical measurement record. This assumption is related to noisy-storage cryptography \cite{NoisyStorage} and to the role of delayed side information in quantum data locking \cite{CosmoLupo,QDLDV,QDLCV}.

\begin{definition}[QCT security model]
\label{QCT-Definition}
The QCT security model consists of delayed-access encryption (Definition~\ref{time-lock}), restricted effective quantum storage (Definition~\ref{full-decoherence}), and authenticated classical communication, where Eve's computation is unrestricted after the protected interval.
\end{definition}

Bob can measure the signal on arrival. Eve may measure part of the
signal and keep the outcome. Any quantum system she retains until
disclosure is subject to Eq.~\eqref{decoherence}.

\subsection{The Khot--Vishnoi (KV) Game}
\label{KVGame}

The Khot--Vishnoi (KV) game is a two-player nonlocal game defined over the Boolean hypercube $G=\{0,1\}^n$ \cite{khot2013,Buhrman_2012}, where the Hadamard subgroup $H\subset G$ of size $n$ partitions $G$ into $2^n/n$ distinct cosets. Alice receives a uniformly random coset $X=u\oplus H$, and Bob receives a correlated coset $Y=u\oplus z\oplus H$. The coordinates of the noise string $z\in\{0,1\}^n$ are independent Bernoulli variables with parameter $\eta\in[0,1/2]$. Alice and Bob output vectors $a\in X$ and $b\in Y$ without communicating. They win exactly when $a\oplus b=z$.

By the Bonami--Beckner hypercontractive inequality \cite{Bonami1970,Beckner1975InequalitiesIF,Buhrman_2012}, the winning probability of any classical strategy without communication is bounded by
\begin{equation}
\label{eq:kv_classic_main}
P_{\mathrm{win}}^{\mathrm{classical}}
\leq n^{-\eta/(1-\eta)} = 2^{-\frac{\eta}{1-\eta}\log_2 n}.
\end{equation}
Because this bound constrains the joint relational winning condition of the nonlocal game rather than single-party symbol guessing after coset disclosure, bounding an eavesdropper's accessible information requires a dedicated hypercontractive reduction.

In contrast, an entangled quantum strategy achieves a constant winning probability using a maximally entangled bipartite state of local dimension $n$ (corresponding to $\log_2 n$ qubits per party) \cite{Buhrman_2012}:
\begin{equation}
\ket{\Phi_n}
= \frac{1}{\sqrt{n}}\sum_{i=1}^n \ket{i}_A\ket{i}_B.
\end{equation}
Alice and Bob perform projective measurements in the phase-state bases corresponding to their respective cosets $X$ and $Y$. Averaging over the Hamming weight $|z|$ of the noise string yields the exact quantum winning probability:
\begin{align}
\label{eq:kv_quantum_main}
P_{\mathrm{win}}^{\mathrm{quant}}
&= \E_z\left[\left(1-\frac{2|z|}{n}\right)^2\right]
\nonumber\\
&= (1-2\eta)^2 + \frac{4\eta(1-\eta)}{n}.
\end{align}
While this bipartite game motivates our state design and measurement bases, our security proofs in Section~\ref{sec:security_proof} are derived directly from the resulting physical prepare-and-measure ensemble.

\subsection{Slepian--Wolf Information Reconciliation}
\label{subsec:SWIR_adaptive}

Alice holds the raw-key block $\mathbf{B}\in\F_n^N$ for the $N$ retained rounds. Bob holds the corresponding detection records $\mathbf{R}$ and cosets $\mathbf{Y}$. By the Slepian--Wolf theorem \cite{slepian1973noiseless}, the achievable asymptotic one-way reconciliation rate on the i.i.d.\ accepted source approaches
\begin{equation}
H(B\mid R,Y,D=1)
\end{equation}
bits per retained symbol with vanishing decoding error.

For practical reconciliation, we describe a rate-adaptive implementation based on non-binary low-density parity-check (LDPC) codes over $\F_n$ \cite{ldpc,Mueller2024} (Appendix~\ref{app:ldpc}). Alice sends a base syndrome $S_{\mathrm{base}}$, supplies supplemental parity symbols when requested, and sends a verification hash tag. These messages follow the protected interval and sifting. The complete adaptive transcript is charged to the classical leakage budget.

\section{The IR-KV-QCT Protocol}
\label{sec:protocol}

We now define the Information-Reconciled Khot--Vishnoi QCT (IR-KV-QCT) protocol, detailing its optical state encoding, multi-photon transmission structure, and classical reconciliation.

\subsection{High-Dimensional Prepare-and-Measure Reduction}

To map the bipartite Khot--Vishnoi game into a practical prepare-and-measure architecture, Alice encodes a string $a \in \{0,1\}^n$ into the relative phases of an $n$-dimensional single-photon state:
\begin{equation}
\label{eq:state_a}
\ket{\psi_a}
= \frac{1}{\sqrt{n}}
\sum_{i=1}^n (-1)^{a_i}\ket{i}.
\end{equation}
Because $H$ is a Hadamard subgroup, the states $\{\ket{\psi_a} : a \in X\}$ form an orthonormal basis for each coset $X$. Preparing $\ket{\psi_a}$ directly reproduces the post-measurement conditional state on Bob's subsystem in the entangled strategy of Section~\ref{KVGame}. In both formulations, the local Hilbert-space dimension is $n$, decoupling the physical optical dimension from the $2^n/n$ cosets of the hypercube partition.

To mitigate channel attenuation, Alice transmits $m$ indistinguishable photons in the same encoded superposition mode. In first quantization, this $m$-copy state is $\ket{\psi_a}^{\otimes m}$; in the Fock representation, it corresponds to
\begin{equation}
\ket{\Psi_a^{(m)}}
=
\frac{(a_{\psi_a}^{\dagger})^m}{\sqrt{m!}}\ket{0},
\end{equation}
where $a_{\psi_a}^{\dagger}=\frac{1}{\sqrt{n}}\sum_{i=1}^n(-1)^{a_i}a_i^{\dagger}$ is the modal creation operator and $\ket{0}$ is the $n$-mode vacuum. Each $n$-mode optical block constitutes one round. The state lies in the $m$-photon symmetric subspace $\Sym^m(\mathbb{C}^n)$. Its dimension bounds the Holevo information of the emitted ensemble before disclosure. Section~\ref{sec:security_proof} derives the information bounds that account for the disclosed cosets.

\begin{remark}[Large-Alphabet Encoding and Reconciliation]
\label{rem:large_alphabet}
Rather than extracting a single bit per round via a Goldreich--Levin hard-core parity \cite{HMQCT,GoldreichLevin1989}, the protocol directly reconciles the $n$-ary raw-key symbols over $\F_n$. Because any incorrect coset outcome differs from the target vector by a non-zero Hadamard codeword of Hamming weight $n/2$, taking an independent random binary parity converts any symbol error into a uniform bit flip with error probability $1/2$ (see Appendix~\ref{app:nogo_gl_reduction}). Retaining the full high-dimensional alphabet preserves the complete detector likelihoods and enables efficient non-binary Slepian--Wolf reconciliation.
\end{remark}

\subsection{Protocol Encoding and Decoding}

For each logical round $j$, Alice independently samples a base string $u_j \xleftarrow{\$} \{0,1\}^n$ to define the coset $X_j = u_j \oplus H$, and selects her encoding vector $a_j \xleftarrow{\$} X_j$. She then samples a noise string $z_j \in \{0,1\}^n$ with independent Bernoulli($\eta$) coordinates to compute the target vector $b_j^* = a_j \oplus z_j$ and the shifted measurement coset $Y_j = X_j \oplus z_j = b_j^* \oplus H$. The corresponding field-valued raw-key symbol over $\F_n$ is $B_j = \iota_{Y_j}(b_j^*)$.

Prior to the arrival of the optical block, Bob decrypts $Y_j$ and configures the projective measurement basis
\begin{equation}
\mathcal B_{Y_j} = \{\ket{\psi_b} : b \in Y_j\}.
\end{equation}
He records the per-mode counts for a photon-number-resolving receiver or the click pattern for a threshold receiver. We write $D_j=1$ for an accepted optical block and $D_j=0$ otherwise.

After the protected interval, sifting, and parameter estimation, Alice forms the block $\mathbf{B}\in\F_n^N$ from the $N$ retained positions. With a sparse parity-check matrix $H_{\mathrm{PC}}\in\F_n^{r_{\mathrm{base}}\times N}$, she computes the base syndrome $S_{\mathrm{base}}=H_{\mathrm{PC}}\mathbf{B}$. Bob combines the syndrome with his local records and the accepted-source likelihoods to reconstruct $\mathbf{B}$ as described in Appendix~\ref{app:ldpc}. The parties verify agreement using an independent two-universal hash.

\subsection{Formal Protocol Execution}

\begin{center}
\rule{\linewidth}{0.6pt}
\textbf{Protocol 1: Information-Reconciled
Khot--Vishnoi QCT}
\rule{\linewidth}{0.6pt}
\end{center}

\noindent
\textbf{Public parameters:}
$n=2^k$, subgroup $H$, encoding-noise parameter $\eta$,
fixed photon number $m$, transmission and acceptance
rules, emission count $T$, retained block size $N$, reconciliation code family,
and correctness and secrecy targets.
Bob has authorized decryption information.

\begin{description}[leftmargin=0pt]

\item[Phase 1]
\textbf{Parameter Generation and Encryption}
\begin{enumerate}[leftmargin=1.4em,itemsep=2pt]
    \item
    Alice generates independent
    $(u_j,a_j,z_j,b_j^*,Y_j)$ for
    $j=1,\ldots,T$
    as defined above.

    \item
    Alice encrypts the measurement cosets and authenticated round identifiers. The common protected interval extends beyond the last quantum transmission by the storage time required in the security model. No coset is disclosed to Eve and no key-dependent public feedback is sent before this interval ends.

    \item
    Bob decrypts the cosets and configures the
    measurements before the corresponding optical
    blocks arrive.
\end{enumerate}

\item[Phase 2]
\textbf{Quantum Transmission and Measurement}
\begin{enumerate}[leftmargin=1.4em,itemsep=2pt]
    \item Alice transmits the fixed-$m$-photon state $\ket{\Psi_{a_j}^{(m)}}$ over the quantum channel.
    \item Bob measures the arriving state in the basis $\mathcal B_{Y_j}$ and records the outcome $R_j$, discarding any signals arriving outside the authenticated timing window.
    \item Bob registers any round yielding at least one detector event as an accepted optical block, with the public selection record accounted for by Theorem~\ref{thm:selection}.
\end{enumerate}

\item[Phase 3]
\textbf{Decoding and Key Recovery}
\begin{enumerate}[leftmargin=1.4em,itemsep=2pt]
    \item Once the relevant protected intervals have elapsed, Alice and Bob authenticate the accepted index list. The session aborts if the retained block size is insufficient for secure key extraction.
    \item The parties select a random test sample and publicly disclose the data required to estimate receiver errors, reserving a predetermined number $N$ of remaining symbols for the final key block.
    \item Alice computes the base syndrome on this retained block. Rate-adaptive supplemental parity information is transmitted interactively if required, subject to a prescribed maximum classical leakage budget.
    \item Bob reconstructs the target block using the syndrome data and local likelihoods. The parties verify sequence agreement via an independent verification hash, aborting the protocol if verification fails.
    \item The parties apply privacy amplification using a fresh, independent two-universal hash seed, extracting the final key if the certified output length is positive and aborting otherwise.
\end{enumerate}
\end{description}
\vspace{-0.4em}\noindent\rule{\linewidth}{1pt}

All key-dependent classical disclosures are included
in the leakage budget.
Authentication costs must be included when reporting
net key expansion.

\section{Threat Model and Adversary Capabilities}
\label{sec:threat_model}

Alice's private source randomness is initially independent of Eve's systems. In the delayed-access reference model, Eve receives the measurement coset $Y$ at the end of the protected interval. Before observing the signal, her prior distribution over the encoded string $A$ is uniform on $\{0,1\}^n$. The signal averaged over this prior is
\begin{equation}
\label{eq:rho_avg}
\overline{\rho}^{(m)}
=
2^{-n}\sum_{a \in \{0,1\}^n}
\left(\ketbra{\psi_a}{\psi_a}\right)^{\otimes m}.
\end{equation}
Because all $m$ photons within a round share the same phase encoding $a$, the copies are correlated across the ensemble, so $\overline{\rho}^{(m)} \neq (\overline{\rho}^{(1)})^{\otimes m}$ in general.

\subsection{Eavesdropping Strategies}
\label{sec:eavesdropping_strategies}

We use the three strategies considered in MUB-QCT \cite[Sec.~4.3]{vyas2020}. They specify what Eve retains through the protected interval.
\begin{enumerate}[label=\Roman*.,leftmargin=1.6em,itemsep=3pt]
    \item \textbf{Delayed measurement.} Eve stores the intercepted quantum systems through the protected interval. She chooses a measurement for the stored systems after receiving the cosets.
    \item \textbf{Immediate measurement.} Eve measures the intercepted signals before disclosure and retains only a classical record $K$. This measurement may act jointly on multiple signals. After disclosure, Eve combines $K$ with the cosets and the public transcript.
    \item \textbf{Hybrid measure-and-store attack.} Before disclosure, Eve applies a quantum instrument that yields a classical record $K$ and a residual quantum register $Q$. She stores $Q$ through the protected interval. After disclosure, she may choose a measurement of the memory output using $K$, the cosets, and the public transcript.
\end{enumerate}

Strategy III includes the delayed strategy by taking $K$ constant and the immediate strategy by taking $Q$ trivial. Any residual register is governed by the effective storage channel $\Phi$ of Definition~\ref{full-decoherence} \cite{HMQCT,attack}. In the ideal reference model, the replacement channel outputs a fixed state independent of the raw symbols and $K$. This reduces the hybrid analysis to the bound on Eve's pre-disclosure measurement record. The real-execution secrecy budget in Eq.~\eqref{smooth} includes errors for both storage replacement and delayed access. To bound Eve's information, we grant her access to the full emitted $m$-photon blocks.

\subsection{Attack Scope Across Rounds}
\label{sec:attack_scope}

\paragraph*{Asymptotic rates under i.i.d.\ attacks.}
Each round is one logical block of $m$ photons. For the asymptotic rates in Section~\ref{sec:key_rate}, Eve applies the same instrument independently across rounds. The instrument may act jointly on all $m$ photons within a round. This is the roundwise interaction structure of a collective attack \cite{RennerPhD}, with the delayed-access and effective-storage conditions of the QCT model. The i.i.d.\ assumption also covers the acceptance rule in the observation-dependent rate analysis.

\paragraph*{Finite-key secrecy under coherent attacks within QCT.}
Alice prepares $T$ rounds independently. Eve may apply a single joint instrument to all $T$ emitted blocks before any coset is disclosed, including blocks that are later discarded. Theorem~\ref{thm:selection} covers this cross-round attack and accounts for the choice of retained rounds and the public transcript. The delayed-access and effective-storage conditions apply to the entire execution.

\paragraph*{Prior QCT protocols.}
The asymptotic HM-QCT analysis also allows joint processing within each round and assumes i.i.d.\ attacks across rounds \cite[Sec.~3.3.1]{HMQCT}. The multi-signal rate of MUB-QCT assumes non-adaptive product measurements within each round and entropy-preserving acceptance \cite[Sec.~5.3]{vyas2020}.

\paragraph*{Round selection and loss.}
Fix the number $T$ of emitted rounds and the number $N$ of retained key symbols before transmission. After the common protected interval, an arbitrary selection procedure returns a set $J\subseteq\{1,\ldots,T\}$ with $|J|=N$, or aborts. The set may depend on detector records, Eve's attack, and subsequent classical processing. Theorem~\ref{thm:selection} bounds the resulting guessing probability with an explicit penalty for the number of possible selected sets. It therefore covers selective forwarding without an entropy-preserving acceptance assumption. Every additional key-dependent announcement is included in $L_{\mathrm{leak}}$.

For optical benchmarking, we also evaluate independent, mode-independent erasures. In that model, the flag is independent of the joint $(B,K,Y)$ used in the secrecy bound, as specified in Section~\ref{sec:key_rate}. Equation~\eqref{eq:asymp_rate_fraction} gives the independent-erasure rate bound. Equation~\eqref{eq:selected_iid_rate} allows observation-dependent acceptance in i.i.d.\ rounds.

\subsection{Whole-Execution Timing and Storage}

Let $B^T$ denote Alice's raw symbols for the $T$ emitted rounds
and $Y^T$ the corresponding measurement cosets. In the real
protocol, Eve receives the ciphertexts. In the simulation, she
receives the same quantum signals and may process them jointly,
but receives $Y^T$ only after the common protected interval.
The simulator obeys the same storage restriction as Eve and may
use unrestricted computation after disclosure.

For every admissible attack, we assume there is such a simulator
for which
\begin{equation}
D_{\mathrm{tr}}\!\left(
  \rho^{\mathrm{real}}_{B^T Y^T O C E R_{\mathrm{ref}}},
  \rho^{\mathrm{sim}}_{B^T Y^T O C E R_{\mathrm{ref}}}
\right)
\leq \epsilon_{\mathrm{lock},T}.
\end{equation}
Here $O$ contains the honest parties' outputs, including the
accept or abort decision, $C$ is the public transcript, and $E$
is Eve's final information. The bound holds in the presence of an untouched external reference $R_{\mathrm{ref}}$ correlated with the protocol inputs. Alice's fresh private randomness is initially independent of Eve's side information.

The storage error $\delta_T$ is defined for the joint residual memory across all $T$ emitted rounds. It includes all allowed encoding, control, and error correction used to retain quantum information through the protected interval. For independent storage channels with per-round error at most $\delta_1$, the triangle inequality gives
$\delta_T\leq\min\{1,T\delta_1\}$.

Appendix~\ref{app:QEC_bounds} illustrates the surface-code overhead for an uncompressed register of $m\log_2 n=24$ logical qubits at $n=64$ and $m=4$. For a one-hour interval, physical gate error rate $10^{-4}$, syndrome extraction cycle $1\ \mu\mathrm{s}$, and target register failure probability $10^{-9}$, the illustrative union-bound estimate gives code distance $19$ and $17{,}304$ physical qubits. The storage assumption in Eq.~\eqref{decoherence} concerns the effective channel and requires a separate bound.

\section{Security Proof and Strategy Reduction}
\label{sec:security_proof}

We first bound the guessing probability and conditional mutual information for the immediate-measurement strategy in Section~\ref{sec:eavesdropping_strategies}. Theorem~\ref{thm:main_security_bound} uses the classical record generated before coset disclosure. The delayed-access and replacement-memory assumptions then relate the reference-model bounds to the real execution.

Let $\vartheta=1-2\eta$ denote the encoding noise bias, and write $V=A\oplus Z$ for Alice's target binary vector, so that the public coset is $Y=V\oplus H$ and the raw-key symbol is $B=\iota_Y(V)$. Because $A$ is uniformly distributed over $\{0,1\}^n$ and independent of the Bernoulli($\eta$) noise string $Z$, their joint distribution factorizes as
\begin{equation}
\label{eq:joint_target_noise}
\Pr[V=v,Z=z]=2^{-n}p_\eta(z),
\end{equation}
where $p_\eta(z)=\eta^{|z|}(1-\eta)^{n-|z|}$. Consequently, $V$ is uniform, $Z$ is statistically independent of $(V,Y)$, and the prior conditional entropy of the raw symbol satisfies $H(B|Y)=\log_2 n$. Averaging over the unobserved noise $Z$ conditioned on $V=v$, Eve's intercepted $m$-copy state is governed by the mixed ensemble
\begin{equation}
\label{eq:conditional_ensemble}
\sigma_v^{(m)}
=
\sum_{z\in\{0,1\}^n}p_\eta(z)
\left(
\ketbra{\psi_{v\oplus z}}{\psi_{v\oplus z}}
\right)^{\otimes m},
\end{equation}
which likewise determines Bob's conditional multi-photon detection likelihoods.

\subsection{Main Security Theorem}

To bound Eve's guessing probability after disclosure from a pre-disclosure measurement, define the hypercontractive scaling factor
\begin{equation}
\label{eq:C_bound}
C_{n,m,\eta}
=
\inf_{p\geq1}
n^{1/p}
\left[1+2\vartheta^2(p-1)\right]^m
\end{equation}
and the corresponding per-round hypercontractive min-entropy rate
\begin{align}
\label{eq:h_hc}
h_{\mathrm{HC}}(n,m,\eta)
&=
\log_2 n-\log_2 C_{n,m,\eta}
\nonumber\\
&=
\sup_{p\geq1}
\left[
\left(1-\frac1p\right)\log_2 n
-
m\log_2\left(1+2\vartheta^2(p-1)\right)
\right].
\end{align}

\begin{theorem}[Direct pre-disclosure bounds]
\label{thm:main_security_bound}
Consider the ensemble in
Eq.~\eqref{eq:conditional_ensemble}.
Eve performs an arbitrary POVM on the $m$ copies
before learning $Y$ and retains its classical outcome
$K$.
Then
\begin{equation}
\label{eq:hypercontractive_bound_step}
\frac1n
\leq
P_{\mathrm{guess}}(B|K,Y)
\leq
\frac{C_{n,m,\eta}}n
\leq1.
\end{equation}
Moreover,
\begin{equation}
\label{eq:information_bound}
I(B;K|Y)
\leq
I_{\mathrm{HC}}(n,m,\eta)
:=
\min\left\{
\log_2 n,
\frac{2m\vartheta^2}{\ln2}
\right\}.
\end{equation}

For $N$ independently generated rounds and an arbitrary
joint POVM before disclosure of their cosets,
\begin{equation}
\label{eq:block_guess}
P_{\mathrm{guess}}(B^N|K,Y^N)
\leq
\left(\frac{C_{n,m,\eta}}n\right)^N.
\end{equation}
These statements apply before selection, or to an
independently selected ensemble. Arbitrary selection is treated in Theorem~\ref{thm:selection}.
\end{theorem}
\begin{proof}
Let $\{M_k\}$ denote Eve's pre-disclosure POVM and define the response function $f_k(a)=\bra{\psi_a}^{\otimes m}M_k\ket{\psi_a}^{\otimes m}$ with uniform expectation $\mu_k=\E_a[f_k(a)]$. Taking a positive-semidefinite decomposition of $M_k$ and separating real and imaginary amplitudes expresses $f_k$ as a sum of squares of real multilinear polynomials on $\{-1,1\}^n$ of Fourier degree at most $m$. Under the uniform measure on the Boolean cube, hypercontractivity implies $\norm{f_k}_r\leq(2r-1)^m\mu_k$ for all $r\geq1$. Conditioned on $V=v$, the outcome likelihood is given by the Boolean noise operator $g_k(v):=\Pr[K=k|V=v]=(T_\vartheta f_k)(v)$. Applying the Bonami--Beckner inequality with $r=1+\vartheta^2(p-1)$ (detailed in Appendix~\ref{app:bonami_beckner}) yields
\begin{equation}
\label{eq:moment_likelihood}
\norm{g_k}_p
\leq
\left[1+2\vartheta^2(p-1)\right]^m\mu_k,
\qquad p\geq1.
\end{equation}

Because each coset $Y$ contains $n$ equally likely target vectors, Eve's optimal post-disclosure guessing probability given $K$ and $Y$ is
\begin{equation}
P_{\mathrm{guess}}(B|K,Y)
=
\frac1n
\sum_k\E_Y\max_{v\in Y}g_k(v).
\end{equation}
Bounding the maximum over $v\in Y$ by the $\ell_p$-norm for any $p\geq1$ gives
\begin{align}
\E_Y\max_{v\in Y}g_k(v)
&\leq
\left(
\E_Y\sum_{v\in Y}g_k(v)^p
\right)^{1/p}
=
n^{1/p}\norm{g_k}_p.
\end{align}
Substituting Eq.~\eqref{eq:moment_likelihood}, summing over $k$ with $\sum_k\mu_k=1$, and optimizing over $p\geq1$ establishes the upper bound in Eq.~\eqref{eq:hypercontractive_bound_step}, while $p=1$ yields the trivial upper bound of $1$ and uniform guessing gives the lower bound $1/n$.

To bound the mutual information, differentiating Eq.~\eqref{eq:moment_likelihood} at $p=1$ yields $\Ent(g_k)\leq2m\vartheta^2\mu_k$, where $\Ent(g)=\E[g\ln g]-(\E g)\ln(\E g)$. Summing over all measurement outcomes gives
\begin{equation}
I(V;K)
=
\frac{1}{\ln 2}\sum_k\Ent(g_k)
\leq
\frac{2m\vartheta^2}{\ln 2}.
\end{equation}
Because $V\leftrightarrow(Y,B)$ is a bijection, the chain rule implies $I(B;K|Y)=I(V;K)-I(Y;K)\leq I(V;K)$, which together with $H(B|Y)=\log_2 n$ proves Eq.~\eqref{eq:information_bound}.

Finally, for a joint measurement across $N$ independent rounds, the collective likelihood $f_k(a_1,\dots,a_N)$ is a sum of squares of real polynomials of degree at most $mN$ over $nN$ independent signs, and each product coset contains $n^N$ equiprobable targets. Repeating the $\ell_p$-norm argument directly yields
\begin{equation}
P_{\mathrm{guess}}(B^N|K,Y^N)
\leq
\inf_{p\geq1}
n^{N(1/p-1)}
\left[1+2\vartheta^2(p-1)\right]^{mN}
=
\left(\frac{C_{n,m,\eta}}{n}\right)^N,
\end{equation}
establishing Eq.~\eqref{eq:block_guess} without requiring multiplicativity assumptions on the optimal joint measurement.
\end{proof}

\begin{corollary}[Storage and transcript reduction]
\label{cor:storage_transcript}
Consider $N$ key rounds satisfying
Theorem~\ref{thm:main_security_bound}.
Let $S$ be an additional classical transcript with
at most $2^{L_{\mathrm{leak}}}$ possible values,
after conditioning on independent public randomness.
In the ideal delayed-access and replacement-memory
model,
\begin{equation}
\label{eq:ideal_min_entropy}
H_{\min}(B^N|K,Y^N,S)
\geq
Nh_{\mathrm{HC}}-L_{\mathrm{leak}}.
\end{equation}
With whole-block storage and delayed-access errors
$\delta_N$ and $\epsilon_{\mathrm{lock},N}$,
\begin{align}
\label{eq:master_security_bound}
P_{\mathrm{guess}}
(B^N|E_{\mathrm{final}})
\leq
\min\big\{
1,\,
2^{L_{\mathrm{leak}}}
(C_{n,m,\eta}/n)^N
+\delta_N+\epsilon_{\mathrm{lock},N}
\big\}.
\end{align}
\end{corollary}

\begin{proof}
By Definition~\ref{time-lock}, replacing the real timelock execution with the delayed-access simulator incurs a trace-distance penalty of at most $\epsilon_{\mathrm{lock},N}$, ensuring that Eve's pre-disclosure measurement $K$ is generated without access to $Y^N$. By Definition~\ref{full-decoherence}, replacing Eve's residual quantum storage channel with the fixed replacement map $\mathcal{F}$ introduces an additional trace-distance error of at most $\delta_N$. Because the output $\tau_Q$ of $\mathcal{F}$ is independent of $B^N$, the quantum register can be traced out without affecting Eve's optimal guessing probability.

In this decoupled reference state, Eve applies a classical estimator $g_s(K,Y^N)$ for each realization $s$ of the public transcript $S$. Summing the conditional guessing probabilities over at most $2^{L_{\mathrm{leak}}}$ distinct transcript values yields
\begin{equation}
P_{\mathrm{guess}}(B^N|K,Y^N,S)
\leq
2^{L_{\mathrm{leak}}}
P_{\mathrm{guess}}(B^N|K,Y^N).
\end{equation}
Substituting Eq.~\eqref{eq:block_guess} and applying the operational definition $H_{\min}(B^N|K,Y^N,S)=-\log_2 P_{\mathrm{guess}}(B^N|K,Y^N,S)$ yields Eq.~\eqref{eq:ideal_min_entropy}, while adding the trace-distance penalties establishes Eq.~\eqref{eq:master_security_bound}.
\end{proof}

\begin{theorem}[Adversarial selection of key rounds]
\label{thm:selection}
Alice generates $T$ independent rounds. Eve performs an arbitrary joint instrument before disclosure of any coset. Work first in the ideal delayed-access and replacement-memory model. Let $\Omega$ be the event that the protocol proceeds to privacy amplification, and let $J$ be the retained $N$-element index set on that event. Suppose $J$ ranges over a family $\mathcal J$ fixed before transmission, with $M=|\mathcal J|$. For unrestricted selection, $M=\binom{T}{N}$. Let the remaining key-dependent transcript $S$ have at most $2^{L_{\mathrm{leak}}}$ possible values for each $J$, after conditioning on independent public randomness. Then
\begin{equation}
\label{eq:selected_guess}
p_\Omega P_{\mathrm{guess}}(B_J\mid K,Y^T,J,S,\Omega)
\leq \min\{p_\Omega,\,M2^{L_{\mathrm{leak}}-Nh_{\mathrm{HC}}}\}.
\end{equation}
Equivalently, on the subnormalized pass state,
\begin{equation}
\label{eq:selected_entropy}
H_{\min}(B_J\mid K,Y^T,J,S)_{\rho^\Omega}
\geq Nh_{\mathrm{HC}}-\log_2M-L_{\mathrm{leak}}.
\end{equation}
This bound allows selection correlated with the raw symbols and Eve's measurement outcomes.
\end{theorem}
\begin{proof}
First fix an index set $j$ of size $N$. Condition on a value $y_{j^c}$ of the other cosets. The signals outside $j$ then form an ancillary state $\sigma_{y_{j^c}}$ independent of $(B_j,Y_j)$. Any POVM $\{M_k\}$ on all $T$ signals induces the POVM
\[
M_k^{(y_{j^c})}
=\tr_{j^c}\!\left[
(\I\otimes\sigma_{y_{j^c}}^{1/2})M_k
(\I\otimes\sigma_{y_{j^c}}^{1/2})\right]
\]
on the selected signals. Its effects are positive and sum to the identity. Applying Theorem~\ref{thm:main_security_bound} for each $y_{j^c}$ and averaging gives
\[
P_{\mathrm{guess}}(B_j\mid K,Y^T)
\leq 2^{-Nh_{\mathrm{HC}}}.
\]
For each pair $(j,s)$, Eve's final estimator is a function of $(K,Y^T)$ once $j,s$ are fixed. Its probability of being correct jointly with $J=j,S=s,\Omega$ is no larger than its unconditional probability of correctly guessing $B_j$. Dropping these events therefore bounds this term by $2^{-Nh_{\mathrm{HC}}}$. Summing over at most $M2^{L_{\mathrm{leak}}}$ pairs proves Eq.~\eqref{eq:selected_guess}. The left-hand side is the guessing probability of the subnormalized pass state, giving Eq.~\eqref{eq:selected_entropy}.
\end{proof}

\paragraph*{Privacy amplification after selection.}
Choose the hash seed independently after $J,S,\Omega$ are determined. The leftover hash lemma applied to the subnormalized pass state gives \cite{TomamichelSchaffnerSmithRenner2011}
\begin{equation}
\label{eq:selected_pa}
p_\Omega D_{\mathrm{tr}}(\rho_{K_A E|\Omega},
\tau_\ell\otimes\rho_{E|\Omega})
\leq \frac12\sqrt{2^{\ell+\log_2M+L_{\mathrm{leak}}-Nh_{\mathrm{HC}}}},
\end{equation}
where $F$ is the public hash seed, $K_A$ is Alice's final key, and $E=(K,Y^T,J,S,F)$ in the reference model, with the independent public randomness understood. Hence the integer key length
\begin{equation}
\label{eq:selected_length}
\ell\leq Nh_{\mathrm{HC}}-\log_2M-L_{\mathrm{leak}}
-2\log_2\frac{1}{2\epsilon_{\mathrm{PA}}}
\end{equation}
is sufficient for secrecy error $\epsilon_{\mathrm{PA}}$ in the reference model. A nonpositive right-hand side causes an abort. For unrestricted selection the exact penalty is $\log_2\binom{T}{N}$, bounded above by $T h_2(N/T)$. For a normalized pass state the entropy bound additionally contains $\log_2 p_\Omega$; Eq.~\eqref{eq:selected_pa} uses the abort-weighted criterion and requires no division by $p_\Omega$.

Whole-execution simulation and storage errors are added after this reduction. They contribute $2(\epsilon_{\mathrm{lock},T}+\delta_T)$ to the abort-weighted secrecy distance. The error parameters cover every signal emitted, including discarded rounds. This accounting also covers an adversary who uses discarded signals as part of a joint measurement.

For each retained index set $J$ and each value of the independent
public randomness, the remaining public transcript on passing runs
has at most $2^{L_{\mathrm{leak}}}$ possible values. We set the
transcript cap to
\begin{equation}
\label{eq:syndrome_leakage_c2}
L_{\mathrm{leak}}
=
(r_{\mathrm{base}}+r_{\mathrm{adapt}})\log_2 n
+t_{\mathrm{ver}}+L_{\mathrm{aux}},
\end{equation}
where $r_{\mathrm{base}}$ and $r_{\mathrm{adapt}}$ are the maximum
numbers of base and supplemental syndrome symbols, and
$t_{\mathrm{ver}}$ is the verification tag length in bits.
The allowance $L_{\mathrm{aux}}$ covers the remaining public
information. This includes the full detection list beyond $J$,
the test positions and disclosed test data, and Bob's requests
for further parity symbols. It also covers the message lengths
and stopping decisions in adaptive reconciliation. Information
already determined by $J$ and the independent public randomness
incurs no additional cost.

\subsection{Multi-Copy Operational Limit}

Under independent erasures, increasing the photon number $m$
raises the probability that Bob detects a block. It also increases
the bound $I_{\mathrm{HC}}(n,m,\eta)$ on Eve's information until
the bound reaches $\log_2 n$. For i.i.d.\ attacks and a
reconciliation cost of $\lambda_{\mathrm{EC}}$ bits per accepted
symbol, the independent-erasure rate bound is positive when
\begin{equation}
\log_2 n
-
I_{\mathrm{HC}}(n,m,\eta)
-
\lambda_{\mathrm{EC}}
>0.
\end{equation}
For $0\leq\eta<1/2$, substituting the nontrivial branch of Eq.~\eqref{eq:information_bound} yields the explicit multi-copy operating condition
\begin{equation}
\label{eq:copy_condition}
m<
\frac{
\ln2\,[\log_2 n-\lambda_{\mathrm{EC}}]
}{
2(1-2\eta)^2
}.
\end{equation}
Because the reconciliation cost can depend on $m$, we evaluate
Eq.~\eqref{eq:copy_condition} separately for each integer copy number.

Alice sends $m$ identical copies of the $n$-dimensional qudit state $\ket{\psi_a}$ in one logical block. Each accepted block contributes one raw symbol with at most $\log_2 n$ bits of entropy. For fixed $\eta<1/2$, the information bound grows by $2(1-2\eta)^2/\ln 2$ bits per copy until it reaches $\log_2 n$. Equation~\eqref{eq:copy_condition} identifies the copy numbers for which enough entropy remains after reconciliation. Under independent erasures, the optimal copy number for this bound maximizes the product of detection probability and secret fraction per accepted block.

For independent erasures, finite-key privacy amplification on $N$ accepted rounds imposes the min-entropy threshold
\begin{equation}
Nh_{\mathrm{HC}}(n,m,\eta)
>
L_{\mathrm{leak}}
+
2\log_2\frac{1}{2\epsilon_{\mathrm{PA}}},
\end{equation}
where $\epsilon_{\mathrm{PA}}$ is the privacy-amplification error parameter. Adversarial selection adds $\Lambda_{\mathrm{sel}}$ to the right-hand side, as derived in Theorem~\ref{thm:selection}. The mutual-information bound $I_{\mathrm{HC}}$ enters the independent-erasure asymptotic rate. The min-entropy bound $h_{\mathrm{HC}}$ governs finite-block key extraction with joint pre-disclosure measurements on all emitted rounds.

\section{Receiver Model and Detection Statistics}
\label{sec:correctness}

Bob configures his measurement basis using the decrypted coset $Y$. We derive the multi-photon detection statistics and the conditional entropy that sets the asymptotic reconciliation cost for the receiver model.

\subsection{Photon Detection Yield}

We model the point-to-point optical link with overall system transmissivity
\begin{equation}
\eta_{\mathrm{ch}}
=
10^{-\alpha L_{\mathrm{fib}}/10},
\qquad
\eta_{\mathrm{sys}}
=
\eta_{\mathrm{ch}}\eta_{\mathrm{rec}}\eta_{\mathrm{det}},
\end{equation}
where $L_{\mathrm{fib}}$ is the fiber length, $\alpha$ is the fiber attenuation coefficient, $\eta_{\mathrm{rec}}$ accounts for receiver insertion loss, and $\eta_{\mathrm{det}}$ is the single-photon detector efficiency. In the numerical receiver comparisons, $\alpha=0.2\ \mathrm{dB/km}$ and $\eta_{\mathrm{rec}}=1$ unless stated otherwise. For an exact $m$-photon input state $\ket{\Psi_a^{(m)}}$ subject to independent photon loss, the probability of detecting at least one signal photon is $P_{\mathrm{signal}}=1-(1-\eta_{\mathrm{sys}})^m$.

Conditioned on Alice's encoded vector $a$ and Bob's decrypted coset $Y$, the ideal Born-rule probability that a surviving single photon is projected onto output mode $b \in Y$ is
\begin{equation}
q_b(a,Y)
=
|\braket{\psi_b|\psi_a}|^2.
\end{equation}
Because of the Bernoulli($\eta$) phase noise $z$ separating $a$ from the target vector $b^* = a \oplus z$, surviving photons distribute across all $n$ basis modes rather than arriving exclusively at $b^*$. To incorporate residual optical misalignment and modal crosstalk, we apply an $n$-ary symmetric error channel with misalignment probability $e_{\mathrm{opt}}$, yielding the effective single-photon mode probabilities
\begin{equation}
\widetilde q_b(a,Y)
=
(1-e_{\mathrm{opt}})q_b(a,Y)
+
\frac{e_{\mathrm{opt}}}{n-1}
[1-q_b(a,Y)].
\end{equation}

Assuming an independent dark-count probability $p_d$ per detector per gate window, the marginal click probability for a specific output mode $b \in Y$ is
\begin{equation}
p_{\mathrm{click},b}
=
1-(1-p_d)
[1-\eta_{\mathrm{sys}}\widetilde q_b(a,Y)]^m.
\end{equation}
Although signal clicks across different output modes are negatively correlated for a fixed photon number $m$, the joint no-click event requires all $m$ photons to be lost and all $n$ detectors to remain silent, giving $P_{\mathrm{no\ click}} = (1-\eta_{\mathrm{sys}})^m(1-p_d)^n$. Consequently, the exact probability that a logical round produces at least one detector event and is accepted is
\begin{equation}
\label{eq:p_succ_det_exact}
p_{\mathrm{acc}}
=
1-(1-\eta_{\mathrm{sys}})^m(1-p_d)^n,
\end{equation}
which includes both signal-triggered rounds and pure dark-count events.

\subsection{Target-Mode Probability and Symbol Error Rate}

For the target vector $b^*=a\oplus z$, averaging the ideal single-photon overlap over the Bernoulli($\eta$) noise string $z$ gives the mean target-mode probability
\begin{align}
\label{eq:bob_quant_succ}
q_{\mathrm{KV}}
&=
\E_z
|\braket{\psi_{a\oplus z}|\psi_a}|^2
\nonumber\\
&=
\E_z\left[
\left(1-\frac{2|z|}{n}\right)^2
\right]
\nonumber\\
&=
(1-2\eta)^2+\frac{4\eta(1-\eta)}{n},
\end{align}
where $\eta$ is Alice's encoding-noise parameter and $e_{\mathrm{opt}}$ describes hardware misalignment. Each off-target $b$ differs from $b^*$ by a balanced nonzero Hadamard codeword. Averaging over the independent noise bits gives the same probability $[1-(1-2\eta)^2]/n$ for every off-target mode. Thus the ideal single-photon hard-decision channel is $n$-ary symmetric conditional on $Y$.

Conditioned on $s \in \{0,\dots,m\}$ surviving signal photons, $a$, and $Y$, the vector of detected signal counts $\mathbf{C} = (C_b)_{b \in Y}$ follows a multinomial distribution,
\begin{equation}
P(\mathbf{C}|a,Y,s)
=
\frac{s!}{\prod_{b \in Y} C_b!}
\prod_{b \in Y}\widetilde q_b(a,Y)^{C_b},
\qquad
\sum_{b \in Y} C_b = s.
\end{equation}
Because all $m$ photons within a round share the same phase noise realization $z$, the conditional count distribution given the target $b^*$ is obtained by averaging the $s$-photon multinomial likelihood over $z$:
\begin{equation}
\label{eq:count_mixture}
P(\mathbf{C}|b^*,Y,s)
=
\sum_{z \in \{0,1\}^n} p_\eta(z)
P(\mathbf{C}|a=b^*\oplus z,Y,s).
\end{equation}
Combining this signal-count mixture with binomial photon loss ($s \sim \mathrm{Binomial}(m,\eta_{\mathrm{sys}})$) and independent per-detector Bernoulli($p_d$) dark events determines the likelihood $P(R|B,Y,D=1)$ of Bob's classical detection record $R$, where a photon-number-resolving receiver observes the total count vector and a threshold receiver observes the binary click pattern $\mathcal{C} \subseteq Y$.

For a hard-decision rule $\widehat{B}(R,Y)$, the effective symbol error rate is
\begin{equation}
\label{eq:qber_exact}
e_{\mathrm{eff}}
=
\Pr[\widehat{B}(R,Y)\neq B\mid D=1].
\end{equation}
Depending on the receiver hardware, Bob can form $\widehat{B}(R,Y)$ via maximum a posteriori (MAP) estimation maximizing $P(B=b|R,Y,D=1)$, plurality voting on the highest photon count (breaking ties uniformly), or uniform random selection among clicking detectors on a threshold receiver. For a threshold receiver with non-empty click set $\mathcal{C}$, uniform click selection achieves an exact symbol error rate $e_{\mathrm{thr}}$ given by
\begin{equation}
1-e_{\mathrm{thr}}
=
\E\left[
\frac{\mathbf{1}\{b^*\in\mathcal{C}\}}
{|\mathcal{C}|}
\,\middle|\,
\mathcal{C}\neq\varnothing
\right],
\end{equation}
which accounts directly for all inter-detector click correlations. Finally, by the data-processing and Fano inequalities, the asymptotic conditional entropy governing soft-decision reconciliation satisfies
\begin{align}
H(B|R,Y,D=1)
&\leq
H(B|\widehat{B},Y,D=1)
\nonumber\\
&\leq H_n(e_{\mathrm{eff}}).
\end{align}
In the multi-photon regime, retaining the full count or click record $R$ preserves soft likelihood information across all $n$ modes, which can reduce the optimal reconciliation entropy relative to the hard-decision Fano bound $H_n(e_{\mathrm{eff}})$.

\section{Secret Key Rate Derivation}
\label{sec:key_rate}

Section~\ref{sec:attack_scope} specifies the attack models used here. We derive
an asymptotic key rate for i.i.d.\ rounds and a finite-key length for joint
pre-disclosure attacks with selection across rounds.

\subsection{Classical Source After Acceptance}

Work in the ideal delayed-access and replacement-memory model of
Section~\ref{sec:threat_model}. After disclosure, Eve holds her classical
measurement record $K$ and the coset $Y$. Her residual quantum register is
in a fixed state independent of these variables and the raw key. In each
emitted round Alice holds $B$, Bob holds $(R,Y)$, and Eve holds $(K,Y)$.
Let $D\in\{0,1\}$ be the public acceptance flag, with
$p_{\mathrm{acc}}=\Pr[D=1]$. Positive rates require $p_{\mathrm{acc}}>0$.
The source for reconciliation is then
\[
 P_1(b,r,k,y)=P_{B R K Y\mid D=1}(b,r,k,y).
\]
Bob may record an erasure in $R$ on rejected rounds. We assume the
entire tuple $(B,R,K,Y,D)$ is i.i.d.\ across emissions. This permits $D$
to depend on the observations within a round. Given a fixed flag string
$d^T$, independence gives a product of the per-round conditional laws.
The accepted tuples therefore have law $P_1^{\otimes s}$ for $s=\sum_i d_i$,
and the discarded tuples are independent of them given the flags.

Alice and Bob distil key from this source by authenticated public
discussion \cite{AhlswedeCsiszarSource,DevetakWinterSource}. Hayashi
constructs an auxiliary wiretap channel from a correlated source by
introducing a new input and publicly announcing its difference from
Alice's source variable \cite[Sec.~VI]{HayashiSource2011}. The protocol
here operates directly on the accepted symbols through reconciliation
and hashing.

\subsection{Asymptotic Secret Key Rate Analysis}

Fix an accepted-source law $P_1$. Let $\lambda_{\mathrm{EC}}$ be a
leakage budget in bits per accepted symbol for a sequence of
reconciliation codes with decoding error tending to zero. Conditional
on the flags and independent public randomness, the full reconciliation
and verification transcript must have at most
$2^{s\lambda_{\mathrm{EC}}+o(s)}$ possible values. One-way
Slepian--Wolf coding achieves any compression rate strictly above
$H(B\mid R,Y,D=1)$ \cite{slepian1973noiseless}. For an adaptive
implementation the same accounting must cover feedback, stopping
decisions and tags, and reliability must hold on the accepted source.

For the product law $P_1^{\otimes s}$, the conditional asymptotic
equipartition property gives, with a smoothing error tending sufficiently
slowly to zero \cite{RennerPhD},
\[
 H_{\min}^{\varepsilon_s}(B^s\mid K^s,Y^s)
 \ge s H(B\mid K,Y,D=1)-o(s).
\]
The sequences on the left contain only accepted rounds. The transcript
chain rule deducts at most $s\lambda_{\mathrm{EC}}+o(s)$ bits.
Two-universal hashing with a fresh public seed then extracts any rate
strictly below the positive difference, with secrecy error tending to
zero. At the Slepian--Wolf limit the positive part of
$I(B;R,Y\mid D=1)-I(B;K,Y\mid D=1)$ gives the direct one-way secret
fraction in the classical specialization of source key distillation
\cite{DevetakWinterSource}.

Since $s/T\to p_{\mathrm{acc}}$ in probability, the achievable lower bound in bits
per emitted block is
\begin{equation}
R_{\mathrm{sec}}\ge
p_{\mathrm{acc}}\,[H(B\mid K,Y,D=1)-\lambda_{\mathrm{EC}}]_+ .
\end{equation}
Here $[x]_+=\max\{0,x\}$. A fixed-length implementation sets
$N=\lfloor(p_{\mathrm{acc}}-\xi)T\rfloor$ for $0<\xi<p_{\mathrm{acc}}$.
The parties choose the $o(T)$ test positions and the $N$ retained positions
using the public flag string and independent public randomness before
revealing any test values. Conditional on the flags and positions, the
retained tuples have law $P_1^{\otimes N}$ and are independent of the test
data. The law of large numbers makes the probability of insufficient
accepted positions vanish. Taking $T\to\infty$ and then $\xi\downarrow0$
gives the factor $p_{\mathrm{acc}}$. The finite-execution secrecy budget
in Eq.~\eqref{smooth} accounts for the whole-execution storage and
delayed-access errors.

\paragraph*{Independent erasures.}
In the optical benchmark Bob's erasure flag is sampled independently
of $(B,K,Y)$ for the pre-disclosure measurement record used to bound
Eve. In the ideal loss model this flag can be generated by independent
photon-survival trials, while Eve is granted a measurement on the
full emitted signal. Thus
\[
 P_{BKY\mid D=1}=P_{BKY},\qquad
 H(B\mid K,Y,D=1)=H(B\mid Y)-I(B;K\mid Y).
\]
Now $H(B\mid Y)=\log_2 n$ and Theorem~\ref{thm:main_security_bound}
bounds the mutual information on this same law. Substitution gives
\begin{equation}
\label{eq:asymp_rate_fraction}
R_{\mathrm{sec}}^{\mathrm{LB}}=
p_{\mathrm{acc}}\,[\log_2 n-I_{\mathrm{HC}}(n,m,\eta)-\lambda_{\mathrm{EC}}]_+ .
\end{equation}
This step requires preservation of the joint law with Eve's record.
Uniformity of $B$ among accepted symbols controls only its marginal.

In the receiver benchmarks, we model the achievable leakage as $\lambda_{\mathrm{EC}}=f_{\mathrm{EC}}H(B\mid R,Y,D=1)$ for a reconciliation inefficiency factor $f_{\mathrm{EC}}\geq1$. For a hard-decision receiver, Fano's inequality gives $f_{\mathrm{EC}}H_n(e_{\mathrm{eff}})$ as a conservative target. Each emitted block occupies $n$ optical modes and carries $m$ photons. Dividing Eq.~\eqref{eq:asymp_rate_fraction} by $m$ or $n$ gives bits per emitted photon or per optical mode. At fixed fiber length $L_{\mathrm{fib}}$ and encoding noise $\eta$, we maximize over the allowed photon numbers $m\in\mathcal M$,
\begin{equation}
R_{\mathrm{sec}}^{\mathrm{opt}}(L_{\mathrm{fib}},n,\eta)
=
\max_{m\in\mathcal M}
R_{\mathrm{sec}}^{\mathrm{LB}}(L_{\mathrm{fib}},n,m,\eta),
\end{equation}
balancing the multi-photon yield gain $p_{\mathrm{acc}}$ against the hypercontractive leakage penalty $I_{\mathrm{HC}}(n,m,\eta)$.

\paragraph*{I.i.d. attacks with observation-dependent acceptance.}
Keep independence across emissions and now allow $D$ to depend on
Bob's and Eve's observations within a round. The unconditional bound
$P_{\mathrm{guess}}(B\mid K,Y)\leq2^{-h_{\mathrm{HC}}}$
still applies because $K$ is obtained before disclosure. Once $D=1$
is fixed, a decision rule optimized for that event is a function
$g(K,Y)$ and can be evaluated on every round. Hence
\[
\begin{aligned}
p_{\mathrm{acc}}P_{\mathrm{guess}}(B\mid K,Y,D=1)
 &=\max_g\Pr[g(K,Y)=B,\ D=1]\\
 &\le\max_g\Pr[g(K,Y)=B]\\
 &=P_{\mathrm{guess}}(B\mid K,Y)\le 2^{-h_{\mathrm{HC}}}.
\end{aligned}
\]
Dividing by $p_{\mathrm{acc}}>0$ and using the unit upper bound gives
\begin{equation}
P_{\mathrm{guess}}(B\mid K,Y,D=1)
\le\min\{1,2^{-h_{\mathrm{HC}}}/p_{\mathrm{acc}}\}.
\end{equation}
On the accepted law, the Shannon entropy of each posterior is at least
the negative logarithm of its largest probability. Averaging and applying
Jensen's inequality gives $H(B\mid K,Y,D=1)\ge
-\log_2 P_{\mathrm{guess}}(B\mid K,Y,D=1)$. The preceding bound therefore
implies $H(B\mid K,Y,D=1)\ge[h_{\mathrm{HC}}+\log_2 p_{\mathrm{acc}}]_+$.

A second bound follows by accounting for the disclosed binary flag.
First, $I(B;D\mid K,Y)\le H(D)=h_2(p_{\mathrm{acc}})$, so
\begin{equation}
H(B\mid K,Y,D)\ge H(B\mid K,Y)-h_2(p_{\mathrm{acc}}).
\end{equation}
The left side averages the accepted and discarded entropies with
weights $p_{\mathrm{acc}}$ and $1-p_{\mathrm{acc}}$. Discarded symbols have entropy at most
$\log_2 n$, and the unconditional entropy on the right is at least
$\log_2 n-I_{\mathrm{HC}}$. Consequently
\begin{equation}
p_{\mathrm{acc}}H(B\mid K,Y,D=1)\ge p_{\mathrm{acc}}\log_2 n-I_{\mathrm{HC}}-h_2(p_{\mathrm{acc}}).
\end{equation}
Taking the larger Shannon-entropy lower bound in the accepted-source
rate gives
\begin{equation}
\label{eq:selected_iid_rate}
R_{\mathrm{sel,iid}}^{\mathrm{LB}}
=p_{\mathrm{acc}}\left[\max\left\{0,\ h_{\mathrm{HC}}+\log_2 p_{\mathrm{acc}},\
\log_2 n-\frac{I_{\mathrm{HC}}+h_2(p_{\mathrm{acc}})}{p_{\mathrm{acc}}}\right\}
-\lambda_{\mathrm{EC}}\right]_+ .
\end{equation}
The leakage must be achievable on the actual accepted source.
For a family of unknown attacks the bound used for key extraction
must hold for every accepted-source law compatible with the observed
parameters and the protocol's leakage and verification rules.

\subsection{Finite-Key Analysis and Composable Security}
\label{finiteKA}

For $T$ emitted rounds and $N$ retained symbols, the starting point is
the subnormalized pass-state min-entropy in Eq.~\eqref{eq:selected_entropy}
of Theorem~\ref{thm:selection}. It allows joint pre-disclosure measurements
and accounts for selection and the public transcript. Set
\begin{equation}
\Lambda_{\mathrm{sel}}=\log_2|\mathcal J|,
\qquad \Lambda_{\mathrm{sel}}\leq\log_2\binom{T}{N}.
\end{equation}
The family $\mathcal J$ must contain every index set the protocol can output and is fixed before transmission. Under unrestricted selection, equality holds. With a predetermined transcript cap $L_{\mathrm{leak}}$, choose a positive integer key length satisfying
\begin{equation}
\label{eq:final_finite_key_rate}
\ell\leq Nh_{\mathrm{HC}}-\Lambda_{\mathrm{sel}}
-L_{\mathrm{leak}}-2\log_2\frac{1}{2\epsilon_{\mathrm{PA}}}.
\end{equation}
For an independently selected ensemble, the direct reference-ensemble bound applies with $\Lambda_{\mathrm{sel}}=0$. Key lengths and transcript caps are fixed for the announced $(T,N)$ session; data-dependent selection of a key-length class requires accounting for that announcement as well.

The composable secrecy criterion is
\begin{equation}
p_{\mathrm{pass}}D_{\mathrm{tr}}(\rho_{K_A E|\mathrm{pass}},
\tau_\ell\otimes\rho_{E|\mathrm{pass}})\leq\epsilon_{\mathrm{sec}},
\end{equation}
where $E$ includes the public hash seed and complete transcript. Joint-state simulation, storage replacement, and privacy amplification give
\begin{equation}
\label{smooth}
\epsilon_{\mathrm{sec}}\leq\epsilon_{\mathrm{PA}}
+2(\delta_T+\epsilon_{\mathrm{lock},T})+\epsilon_{\mathrm{est}}.
\end{equation}
The parameter $\epsilon_{\mathrm{est}}$ is needed only for confidence statements used in the security parameters. Receiver-error estimation used solely to size reconciliation does not change the source-ensemble theorem: decoding failure is handled by verification and abort. If a confidence event is used to select a positive security bound, its failure probability is included in $\epsilon_{\mathrm{est}}$.

Verification with an independent $t_{\mathrm{ver}}$-bit two-universal tag gives
\[
\Pr[K_A\ne K_B\text{ and no abort}]\leq
\epsilon_{\mathrm{cor}}=2^{-t_{\mathrm{ver}}}.
\]
The tag and all adaptive stopping messages are included in $L_{\mathrm{leak}}$. Authentication failure is added to the total security budget, and authentication key consumption is subtracted when reporting net expansion. The complete proof permits arbitrary pre-disclosure joint measurements and arbitrary subsequent selection within the stated source, timing, and effective-storage model.

As a finite-block example, take $n=1024$, $m=2$, $\eta=0.01$,
$T=100\,000$, and $N=90\,000$. In addition to the cost of
announcing $J$, assume a cap of $L_{\mathrm{leak}}=70\,000$ bits
for the remaining public transcript defined in
Eq.~\eqref{eq:syndrome_leakage_c2}. Then $h_{\mathrm{HC}}=2.11757376$ and $\log_2\binom{T}{N}=46\,891.66574$ bits. With $\epsilon_{\mathrm{PA}}=10^{-10}$, Eq.~\eqref{eq:final_finite_key_rate} permits $\ell=73\,625$ bits. The session outputs this key only if the retained-size, transcript-cap, and verification conditions are met. This is a security-length calculation conditional on completion; its completion probability depends on the channel and reconciliation implementation. Whole-execution storage, encryption, and authentication errors must fit the total security target.

\section{Performance Evaluation and Hardware Feasibility}
\label{sec:performance}

\begin{figure*}[t]
\centering
\includegraphics[width=\linewidth]
{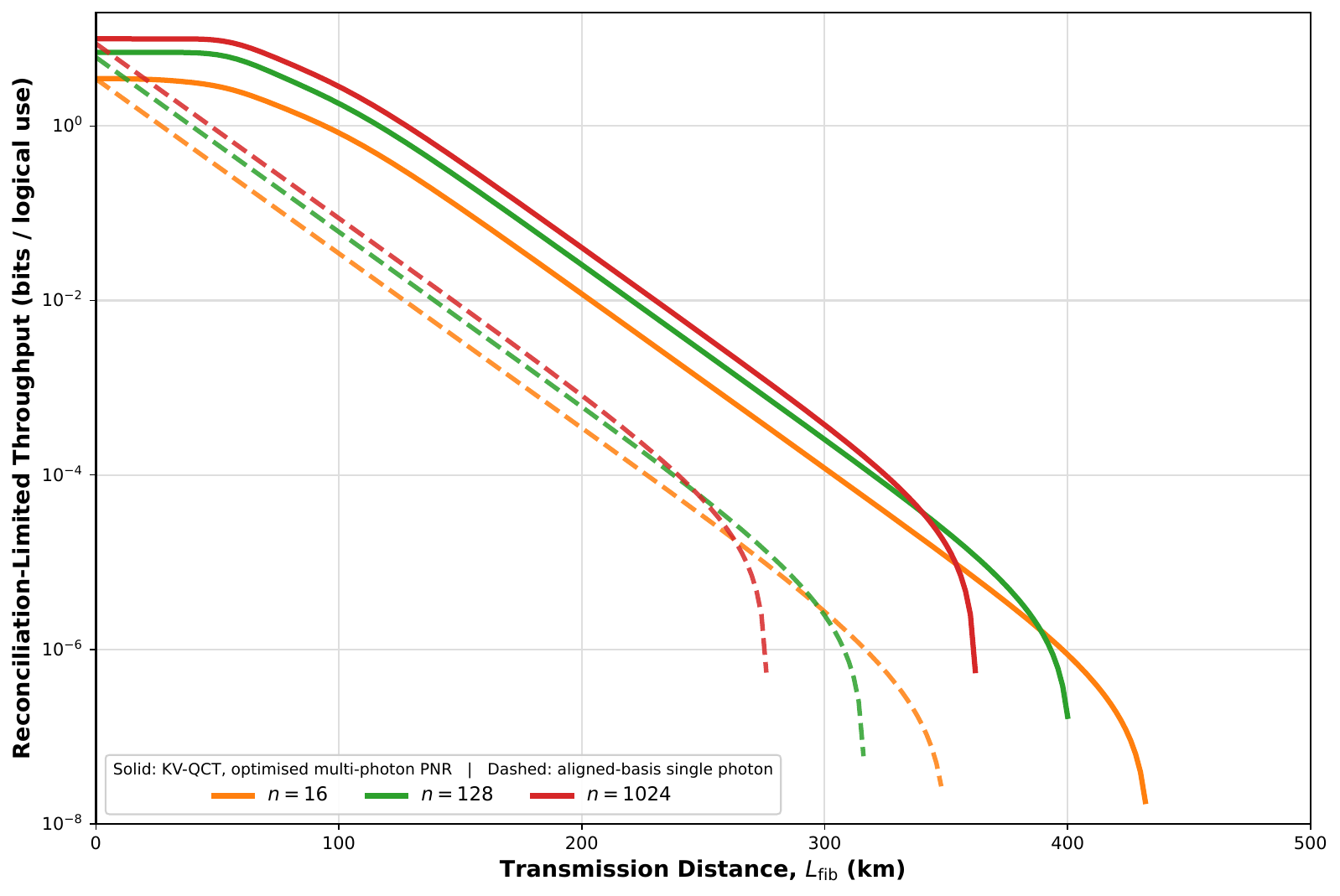}
\caption{
Receiver throughput before accounting for Eve's side information, in bits per emitted $n$-mode block. Solid curves show photon-count plurality decisions optimized over $1\leq m\leq96$. Dashed curves show an aligned-basis single-photon reference. Both are shown for $n\in\{16,128,1024\}$. The plotted quantity is $p_{\mathrm{acc}}[\log_2 n-f_{\mathrm{EC}}H_n(e_{\mathrm{eff}})]_+$. Parameters are $\alpha=0.2\ \mathrm{dB/km}$, $\eta_{\mathrm{det}}=0.9$, $\eta_{\mathrm{rec}}=1$, $p_d=10^{-8}$ per detector per gate, $e_{\mathrm{opt}}=0.01$, and $f_{\mathrm{EC}}=1.15$. The encoding-noise parameter is $\eta=0.1$ for the KV receiver and $\eta=0$ for the aligned-basis reference.
}
\label{fig:key_rate}
\end{figure*}

Figure~\ref{fig:key_rate} evaluates detection and hard-decision reconciliation for the multi-photon receiver. The subsequent secret-key benchmarks include the information and entropy bounds from Theorem~\ref{thm:main_security_bound}.

\subsection{Operational Scaling and Simulation Results}

Increasing $m$ increases the signal detection probability $P_{\mathrm{signal}}=1-(1-\eta_{\mathrm{sys}})^m$. At 50~km with $\alpha=0.2\ \mathrm{dB/km}$ and unit receiver and detector efficiencies, $\eta_{\mathrm{sys}}=0.1$ and the yields are
\begin{center}
\begin{tabular}{cc}
\toprule
$m$ & $P_{\mathrm{signal}}$\\
\midrule
1 & 0.1000\\
4 & 0.3439\\
25 & 0.9282\\
\bottomrule
\end{tabular}
\end{center}
When $m\eta_{\mathrm{sys}}\ll1$, the yield is approximately $m\eta_{\mathrm{sys}}$. At fixed $m$ this preserves the exponential dependence on fiber length. Soft-decision reconciliation can use the full detection record $R$ to reduce the reconciliation cost relative to the hard-decision Fano bound in Fig.~\ref{fig:key_rate}.

The receiver curves use $81\,920$ sampled encoding-noise strings at
each receiver dimension. For each surviving photon count $s$, we
estimated plurality success using the signal-count mixture in
Eq.~\eqref{eq:count_mixture} and averaged analytically over independent
dark events and uniform tie-breaking. We then averaged over binomial
photon loss and conditioned on at least one detector event.

The security penalty comes from Eve's pre-disclosure measurement record conditioned on the disclosed coset. For $n=1024$ and $\eta=0.1$, Eq.~\eqref{eq:information_bound} gives
\begin{equation}
I_{\mathrm{HC}}(1024, m, 0.1)
=
\min\{10,\, 1.84665\,m\}
\quad\text{bits}.
\end{equation}
Evaluating the single-round guessing probability upper bound $q_m^{\mathrm{UB}} := C_{n,m,\eta}/n$, the hypercontractive min-entropy rate $h_{\mathrm{HC}}$, and the mutual-information penalty $I_{\mathrm{HC}}$ across representative photon numbers gives:
\begin{center}
\begin{tabular}{rrrr}
\toprule
$m$ &
$q_m^{\mathrm{UB}}$ &
$h_{\mathrm{HC}}$ (bits) &
$I_{\mathrm{HC}}$ (bits)\\
\midrule
1 & 0.02280 & 5.45505 & 1.84665\\
2 & 0.12405 & 3.01101 & 3.69330\\
3 & 0.36981 & 1.43516 & 5.53995\\
4 & 0.71734 & 0.47927 & 7.38660\\
5 & 0.97211 & 0.04081 & 9.23325\\
25 & 1.00000 & 0 & 10\\
\bottomrule
\end{tabular}
\end{center}
Although $m=25$ gives a high receiver detection yield, its information bound saturates the full $10$-bit raw-key entropy ($I_{\mathrm{HC}} = 10$ bits), so this setting gives a zero secret-rate lower bound. The single-outcome benchmark below gives positive asymptotic margins for $m=1,2$ at $\eta=0.1$.

\subsection{Quantifying the Slepian--Wolf Leakage Margin}

To evaluate the reconciliation overhead, we account for the intrinsic Khot--Vishnoi encoding noise $\eta$. At $n=1024$ and $\eta=0.10$, Eq.~\eqref{eq:bob_quant_succ} gives an ideal single-photon target fidelity of $q_{\mathrm{KV}} = 0.6403515625$, corresponding to an intrinsic symbol error rate of $e_{\mathrm{KV}} = 1 - q_{\mathrm{KV}} = 0.3596484375$. Over the resulting $n$-ary symmetric channel, the conditional entropy evaluates to $H_{1024}(e_{\mathrm{KV}}) \simeq 4.53837$ bits, requiring $\lambda_{\mathrm{EC}} = f_{\mathrm{EC}} H_{1024}(e_{\mathrm{KV}}) \simeq 5.21912$ bits per accepted symbol at a reconciliation inefficiency of $f_{\mathrm{EC}} = 1.15$.

For $m=1$, subtracting both the adversarial information penalty ($I_{\mathrm{HC}} \le 1.84665$ bits) and the reconciliation leakage yields an asymptotic i.i.d.\ secret-key fraction of
\begin{equation}
r_{\mathrm{sec}}^{\mathrm{LB}}
:=
\frac{R_{\mathrm{sec}}^{\mathrm{LB}}}{p_{\mathrm{acc}}}
=
10 - 1.84665 - 5.21912
\simeq 2.93423
\end{equation}
bits per accepted symbol, conditioned on the QCT storage, delayed-access, acceptance, and reconciliation assumptions. Scaling the Hilbert-space dimension across $n \in \{16, 128, 1024\}$ for $m=1$, $\eta=0.10$, and $f_{\mathrm{EC}}=1.15$ demonstrates the logarithmic growth of the net secret-key fraction:
\begin{center}
\begin{tabular}{rrrr}
\toprule
$n$ &
$H_n(e_{\mathrm{KV}})$ (bits) &
$f_{\mathrm{EC}}H_n(e_{\mathrm{KV}})$ (bits) &
$r_{\mathrm{sec}}^{\mathrm{LB}}$ (bits)\\
\midrule
16 & 2.24098 & 2.57713 & 0\\
128 & 3.43659 & 3.95208 & 1.20127\\
1024 & 4.53837 & 5.21912 & 2.93423\\
\bottomrule
\end{tabular}
\end{center}
When hardware misalignment $e_{\mathrm{opt}} = 0.01$ is included at $n=1024$, the effective readout fidelity becomes
\begin{equation}
q_{\mathrm{read}}
=
(1-e_{\mathrm{opt}})q_{\mathrm{KV}}
+
\frac{e_{\mathrm{opt}}}{n-1}
(1-q_{\mathrm{KV}}),
\end{equation}
yielding an asymptotic secret fraction of approximately $2.85466$ bits per accepted signal event prior to dark counts, or $2.56919$ bits per logical channel use at zero fiber distance with $\eta_{\mathrm{det}} = 0.9$ and $\eta_{\mathrm{rec}} = 1$. In the finite-block regime, replacing asymptotic Shannon entropy with the unsmoothed hypercontractive min-entropy rate $h_{\mathrm{HC}}$ yields a stricter baseline margin of
\begin{equation}
\Delta_{\mathrm{fin}}
:=
h_{\mathrm{HC}} - \lambda_{\mathrm{EC}}
\simeq
5.45505 - 5.21912
=
0.23593
\end{equation}
bits per accepted symbol for $m=1$ with ideal readout, prior to finite-sample statistical and privacy-amplification overhead.

\paragraph*{Receiver used for the analytical table.}
For $m>1$, Table~\ref{tab:eta_tradeoff} uses a conservative receiver that chooses one detected signal photon uniformly and discards the other outcomes. Under independent loss, ideal readout, and zero dark counts, the selected outcome has exactly the single-photon $n$-ary symmetric distribution. The same reconciliation leakage therefore applies for every $m$. A photon-number-resolving receiver implements this choice by sampling a mode with probability proportional to its detected count. This rule is distinct from plurality voting and gives an explicit attainable benchmark when codes reach the assumed efficiency.

\begin{table*}[t]
\centering
\caption{Trade-off between encoding noise $\eta$, reconciliation leakage $\lambda_{\mathrm{EC}} = f_{\mathrm{EC}} H_n(e_{\mathrm{KV}})$, adversarial pre-disclosure bounds ($I_{\mathrm{HC}}$ and $h_{\mathrm{HC}}$), asymptotic i.i.d.\ secret-key fraction $r_{\mathrm{sec}}^{\mathrm{LB}} = [\log_2 n - I_{\mathrm{HC}} - \lambda_{\mathrm{EC}}]_+$, and unsmoothed finite-block margin $\Delta_{\mathrm{fin}} = h_{\mathrm{HC}} - \lambda_{\mathrm{EC}}$ at $n=1024$ and $f_{\mathrm{EC}}=1.15$ under ideal readout. All entropic quantities are reported in bits per accepted symbol.}
\label{tab:eta_tradeoff}
\begin{tabular*}{\textwidth}{@{\extracolsep{\fill}}cccccccc}
\toprule
& & & & \multicolumn{2}{c}{$r_{\mathrm{sec}}^{\mathrm{LB}}$ (bits)} & \multicolumn{2}{c}{$\Delta_{\mathrm{fin}}$ (bits)} \\
\cmidrule(lr){5-6} \cmidrule(lr){7-8}
$\eta$ &
$e_{\mathrm{KV}}$ &
$\lambda_{\mathrm{EC}}$ (bits) &
$I_{\mathrm{HC}}^{(m=1)}$ (bits) &
$m=1$ &
$m=2$ &
$m=1$ &
$m=2$ \\
\midrule
0.10 & 0.3596 & 5.2191 & 1.8467 & 2.9342 & 1.0876 & $+0.2359$ & $-2.2081$ \\
0.05 & 0.1898 & 2.9888 & 2.3372 & 4.6740 & 2.3369 & $+2.1639$ & $-0.4901$ \\
0.02 & 0.0783 & 1.3563 & 2.6592 & 5.9846 & 3.3254 & $+3.6280$ & $+0.8544$ \\
0.01 & 0.0396 & 0.7312 & 2.7711 & 6.4977 & 3.7265 & $+4.1988$ & $+1.3864$ \\
\bottomrule
\end{tabular*}
\end{table*}

Table~\ref{tab:eta_tradeoff} shows how the encoding noise $\eta$
affects Bob and Eve. At $n=1024$, reducing $\eta$ from $0.10$ to
$0.01$ lowers the single-photon reconciliation cost from $5.219$
to $0.731$ bits per accepted symbol. Over the same range, the
upper bound on Eve's information rises from $1.847$ to $2.771$
bits. The saving in reconciliation exceeds the increase in Eve's
information bound, so the asymptotic secret-key lower bound rises
from $2.934$ to $6.498$ bits per accepted symbol.

With ideal readout, the intrinsic symbol error vanishes as
$\eta\to0$. For one photon in 1024 modes, the independent-erasure
bound then approaches $10-2/\ln 2 \simeq 7.115$ secret bits per
accepted block. Here $\eta$ is chosen by Alice. Optical
misalignment contributes a separate error, $e_{\mathrm{opt}}$.

\paragraph*{Copy number and secret-key throughput.}
We compare fixed-photon-number blocks at $\eta=0.01$ and $f_{\mathrm{EC}}=1.15$. The receiver samples one detected photon uniformly. We assume zero dark counts, ideal mode readout, and system transmissivity $\eta_{\mathrm{sys}}=0.9\,10^{-0.2L_{\mathrm{fib}}/10}$ with $L_{\mathrm{fib}}$ in km. At $n=1024$, the independent-erasure bound gives $6.498$, $3.727$, and $0.955$ secret bits per accepted symbol for $m=1,2,3$, respectively. The corresponding bounds per emitted block are obtained by multiplying by the acceptance probability $p_{\mathrm{acc}}^{(m)}=1-(1-\eta_{\mathrm{sys}})^m$. At $m\geq4$, the information penalty reaches the full ten-bit alphabet entropy.

At 50~km, the single-photon detection probability in this benchmark
is $0.09$. A protocol carrying one binary raw symbol per block,
as in HM-QCT and MUB-QCT~\cite{HMQCT,vyas2020}, can yield at most
one secret bit per accepted block for a single receiver. At the
same detection probability, this gives an upper limit of $0.090$
secret bits per emitted block. For $n=1024$ and one photon,
IR-KV-QCT gives a lower bound of $6.498$ secret bits per accepted
block, or $0.585$ per emitted block, under the stated readout and
reconciliation assumptions. This comparison fixes the photon number
and detection probability. The rate in bits per second also depends
on the receiver loss and the duration of an optical block.

\begin{figure*}[t]
\centering
\includegraphics[width=\linewidth]{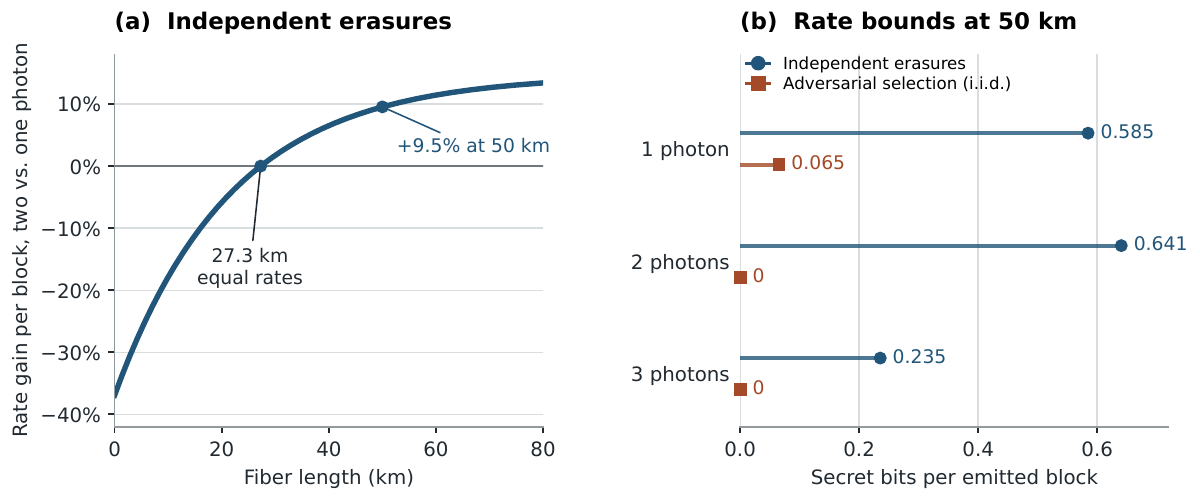}
\caption{Copy number and asymptotic secret-key rate in 1024 modes.
(a) Percentage change in the independent-erasure rate bound per emitted
block when Alice sends two photons instead of one. Zero marks equal rates.
(b) Absolute lower bounds at $50$~km for one, two, and three photons.
The observation-dependent comparison assumes acceptance probabilities
of $0.0900$, $0.1719$, and $0.2464$ for the three photon numbers,
respectively, and achievable leakage of $0.7312$ bits per accepted
symbol. A zero denotes a vanishing lower bound. Both panels use
$\eta=0.01$, $f_{\mathrm{EC}}=1.15$, ideal mode readout, and uniform
selection of one detected photon. Rates exclude authentication costs.}
\label{fig:certified_rates}
\end{figure*}

Figure~\ref{fig:certified_rates}(a) compares two photons with one under
independent erasures. The rate bounds cross at $27.3$~km. At $50$~km,
a second photon raises the acceptance probability from $0.090$ to
$0.172$, while the secret fraction falls from $6.498$ to $3.727$
bits per accepted block. Their product rises from $0.585$ to $0.641$
bits per emitted block, a $9.5\%$ gain. The largest absolute gain
is $0.0612$ bits per emitted block at $42.3$~km. With three photons,
the secret fraction falls to $0.955$ bits per accepted block.
Since $p_{\mathrm{acc}}^{(3)}/p_{\mathrm{acc}}^{(2)}\leq3/2$, three photons yield a smaller rate bound
than two throughout this independent-erasure benchmark.

Figure~\ref{fig:certified_rates}(b) compares the two acceptance models
at 50~km using the same acceptance probabilities and assuming that
$\lambda_{\mathrm{EC}}\simeq0.7312$ bits per accepted symbol is
achievable on each accepted source. At a single-photon acceptance
probability of $0.09$, Eq.~\eqref{eq:selected_iid_rate} gives $0.065$
bits per emitted block. The lower bound vanishes for two and three
photons at this distance. With the same leakage target and the modeled
distance-dependent yield, the lower bounds reach zero at $60.9$,
$31.2$, and $8.9$~km for one, two, and three photons, respectively.

\begin{figure*}[t]
\centering
\includegraphics[width=\linewidth]{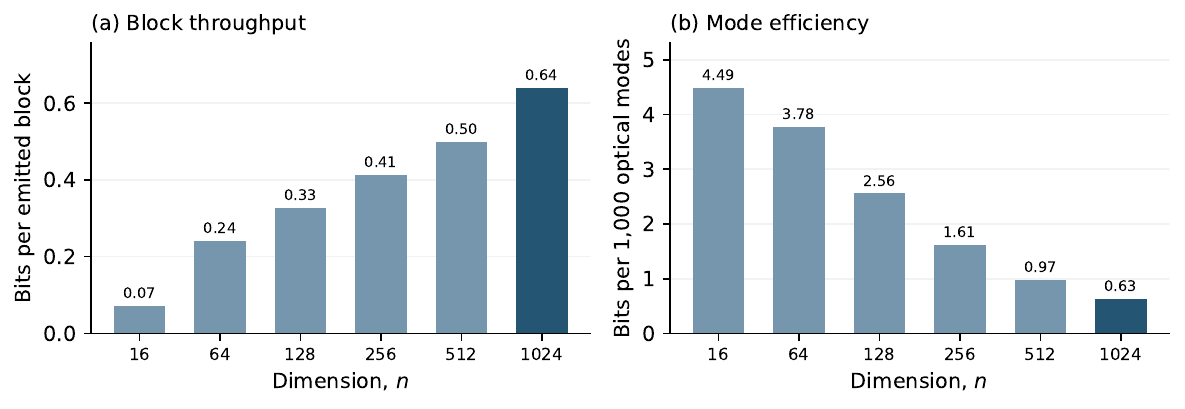}
\caption{Receiver-dimension comparison at 50 km under independent erasures. Each dimension uses the copy number that maximizes the lower bound per emitted block. Panel (a) gives this bound. Panel (b) divides it by the number of optical modes and reports the result per thousand modes. The encoding noise, readout model and optical efficiency are common to all dimensions.}
\label{fig:dimension_rates}
\end{figure*}

\paragraph*{Dependence on receiver dimension.}
Figure~\ref{fig:dimension_rates} compares six dimensions at $50$ km under independent erasures. For each dimension we maximize the bound over integer $m\geq1$ at fixed encoding noise. Evaluating $m=1,2,3$ suffices because the information penalty saturates at $m\geq4$ for every dimension shown. The maximizing copy number is one for $n=16,64,128,256,512$ and two for $n=1024$.

Increasing the dimension from 128 to 1024 raises the block throughput from $0.327$ to $0.641$ secret bits at this distance. At fixed $m=1$, the 1024-mode bound is already $0.585$ bits per block. Adding the second photon raises this value by $9.5\%$. The respective mode efficiencies of the optimized 128- and 1024-mode receivers are $2.56$ and $0.626$ secret bits per thousand modes. The larger alphabet increases throughput when the block clock is held fixed. Its lower bound in bits per second exceeds that of the 128-mode receiver if its frame duration is less than $1.96$ times as long, assuming the optical efficiencies used here. Equal-width time bins with negligible guard intervals would instead increase the frame duration eightfold. A spatial implementation can measure the modes in parallel, with insertion loss and detection efficiency set by the receiver hardware.

\subsection{Detector Noise Tolerance}

Multiplexing $n$ parallel detection modes introduces an aggregate per-gate dark-count probability of
\begin{equation}
\label{eq:pd_threshold}
P_{\mathrm{dark}}
=
1-(1-p_d)^n
\simeq np_d
\qquad (np_d\ll1).
\end{equation}
For $n=1024$ and a per-detector dark-count probability of $p_d = 10^{-8}$ (achievable with commercial superconducting nanowire single-photon detectors operating at sub-nanosecond coincidence gates \cite{snspd,snspd1}), the aggregate dark-event probability per logical block is $P_{\mathrm{dark}} \simeq 1.024 \times 10^{-5}$.

While $P_{\mathrm{dark}}$ is small per emitted round, its relative weight among accepted events increases with fiber attenuation because false acceptances triggered purely by dark counts occur with probability
\begin{equation}
\Pr[\text{no signal and a dark event}]
=
(1-\eta_{\mathrm{sys}})^m
[1-(1-p_d)^n].
\end{equation}
Under independent detector noise, dark-only events carry zero correlation with Alice's target symbol and progressively elevate the conditional reconciliation entropy $H(B|R,Y,D=1)$ as channel loss approaches the dark-count noise floor. Consequently, the maximum tolerable dark-count rate for a given deployment must be determined self-consistently from the positive-rate condition in Eq.~\eqref{eq:asymp_rate_fraction} (or the finite-block threshold in Eq.~\eqref{eq:final_finite_key_rate}) for the chosen $(n, m, \eta)$ parameters, alongside hardware constraints on gate width, detector dead time, and correlated afterpulsing \cite{snspd,snspd1}.

\section{Physical Feasibility and Technological Limitations}
\label{sec:feasibility}

Bob configures his receiver before the photons arrive and stores the
detection record for classical post-processing. Using the block-rate
benchmarks to estimate bits per second requires measuring receiver
loss, frame duration, and the reconciliation leakage on the retained
data at each dimension. A physical implementation also needs bounds
on the whole-execution storage and delayed-access errors in
Eq.~\eqref{smooth}.

\subsection{Receiver Complexity and High-Dimensional Interferometry}

For a coset $Y = y \oplus H$ with chosen representative $y \in \{0,1\}^n$ and optical modes indexed by $x \in \F_2^k$ ($n = 2^k$), the measurement basis transformation is given by the unitary operator
\begin{equation}
U_Y = D_y W_n,
\end{equation}
where
\begin{equation}
D_y = \sum_{x \in \F_2^k} (-1)^{y_x}\ketbra{x}{x},
\qquad
W_n = H_2^{\otimes k}
\end{equation}
denote a binary diagonal phase mask and the $k$-fold Walsh--Hadamard transform, respectively. Prior to computational-basis detection, Bob applies $U_Y^\dagger = W_n D_y$ to the incoming optical state. Rather than requiring a generic $\mathcal{O}(n^2)$ universal interferometer, this structured Walsh--Hadamard transform can be realized using a fixed spatial butterfly network comprising $\mathcal{O}(n\log n)$ two-mode beam splitters at $\mathcal{O}(\log n)$ optical depth, preceded by a programmable binary phase modulator. Even with this reduced gate complexity, maintaining low insertion loss, sub-wavelength phase stability, high modal visibility, and rapid phase switching remains a central experimental challenge \cite{MZI}.

Alternative physical encodings—including spatial-mode arrays, orbital angular momentum (OAM), and time-bin multiplexing—offer distinct resource trade-offs \cite{OAM,timebin,timebin1,timebin2}. In particular, time-bin architectures allow Bob to resolve $n$ logical outcomes using a small number of physical detectors by multiplexing arrivals across sequential time slots, trading spatial hardware scaling for longer frame durations and increased detector gate counts (see Appendix~\ref{app:receiver_scaling}). Furthermore, because selecting an arbitrary coset $Y$ requires $\log_2(2^n/n) = n - \log_2 n$ bits per logical round, scaling to large dimensions imposes a substantial classical decryption and phase-control bandwidth that must be budgeted alongside the optical clock rate and insertion loss.

Finally, our analytical security and yield bounds model an exact $m$-photon Fock-state source. In practical deployments using attenuated phase-randomized coherent states with mean photon number $\mu$, the emitted pulse is a Poisson mixture across photon-number sectors, modifying the single-round signal yield to
\begin{equation}
P_{\mathrm{signal}} = 1 - e^{-\mu\eta_{\mathrm{sys}}}.
\end{equation}
Extending the fixed-copy security guarantees to weak coherent sources requires explicitly bounding the multi-photon Poisson tails (for example, via decoy-state parameter estimation) as well as enforcing phase randomization across photon-number sectors to prevent coherent phase-reference attacks.

\subsection{Reconciliation Overhead and Computational Latency}
Non-binary LDPC reconciliation operates across the retained block of $N$ symbols over the finite field $\F_n$, where decoding performance depends jointly on the field size, code rate, parity-check node degrees, iteration budget, and the fidelity of the input channel likelihoods. As established in Section~\ref{sec:correctness}, feeding the full multi-photon count or click likelihoods $P(R|B,Y,D=1)$ into the decoder preserves soft information across all $n$ modes and can reduce the reconciliation cost relative to hard-decision symbol decoding.

Fourier-domain belief propagation has check-node update complexity $\mathcal{O}(d_{\mathrm c}n\log n)$ for a check of degree $d_{\mathrm c}$ \cite{DeclercqFossorier2007}. Hardware decoders have demonstrated high throughput in related regimes \cite{decoder1}. We use $f_{\mathrm{EC}}=1.15$ as a benchmark target. An implementation at the target field size and channel conditions should report frame-error rate, cumulative transcript length, decoding latency, and verification overhead. Bob performs this processing on the stored classical detection record.

\section{Conclusion}
\label{sec:conclusion}

The IR-KV-QCT protocol encodes one $n$-ary raw symbol in an optical
block of $n$ modes. Bob obtains the measurement coset before the
photons arrive and uses his classical detection record for reconciliation.
Under delayed-access encryption and restricted quantum storage,
Boolean hypercontractivity bounds the information Eve can obtain
after disclosure from a measurement made before disclosure. The
finite-key analysis also accounts for adversarial selection of the
retained rounds.

In the ideal-reference benchmark at 50~km with independent erasures
and ideal mode readout, one photon in 1024 modes gives a lower bound
of $0.585$ secret bits per emitted block. A second photon raises
this bound to $0.641$ bits. Under i.i.d.\ observation-dependent
acceptance, the single-photon bound is $0.065$ bits per emitted block
at acceptance probability $0.09$ and achievable leakage of $0.731$
bits per accepted symbol. Translating these block rates to bits per
second requires the receiver loss, frame duration, and reconciliation
leakage achieved with measured detection records.

Extending the analysis to phase-randomized weak coherent sources
requires a bound across photon-number sectors. For a fixed-photon
source, tighter bounds on Eve's information and on the cost of
adversarial selection could enlarge the certified operating region.

\backmatter

\section*{Acknowledgements}
The author thanks Romain All\'eaume for suggesting the initial connection
between the Khot--Vishnoi game and high-dimensional quantum key distribution.

\section*{Statements and Declarations}

\paragraph*{Funding}
The author received no specific funding for this work.

\paragraph*{Competing interests}
The author declares no competing interests.

\paragraph*{Data availability}
No datasets are provided with this article.

\paragraph*{Use of AI-assisted tools}
The author used ChatGPT (OpenAI) and Gemini (Google) for assistance with
checking equations and refining the presentation of the security analysis.
The author takes responsibility for the final manuscript.

\bibliographystyle{plainnat}
\bibliography{biblio}

@article{snspd1,
  title = {Fast High-Efficiency Photon-Number-Resolving Parallel Superconducting Nanowire Single-Photon Detector},
  author = {Stasi, Lorenzo and Gras, Ga\"etan and Berrazouane, Riad and Perrenoud, Matthieu and Zbinden, Hugo and Bussi\`eres, F\'elix},
  journal = {Phys. Rev. Appl.},
  volume = {19},
  issue = {6},
  pages = {064041},
  numpages = {8},
  year = {2023},
  month = {Jun},
  publisher = {American Physical Society},
  doi = {10.1103/PhysRevApplied.19.064041},
  url = {https://link.aps.org/doi/10.1103/PhysRevApplied.19.064041}
}

@article{timebin,
  title = {Efficient Time-Bin Encoding for Practical High-Dimensional Quantum Key Distribution},
  author = {Vagniluca, Ilaria and Da Lio, Beatrice and Rusca, Davide and Cozzolino, Daniele and Ding, Yunhong and Zbinden, Hugo and Zavatta, Alessandro and Oxenl\o{}we, Leif K. and Bacco, Davide},
  journal = {Phys. Rev. Appl.},
  volume = {14},
  issue = {1},
  pages = {014051},
  numpages = {8},
  year = {2020},
  month = {Jul},
  publisher = {American Physical Society},
  doi = {10.1103/PhysRevApplied.14.014051},
  url = {https://link.aps.org/doi/10.1103/PhysRevApplied.14.014051}
}

@INPROCEEDINGS{decoder1,
  author={Subramaniyan, Srinivasan and Ferraz, Oscar and Ashuthosh, M. R. and Krishna, Santosh and Wang, Guohui and Cavallaro, Joseph R. and Silva, Vitor and Falcao, Gabriel and Purnaprajna, Madhura},
  booktitle={2020 IEEE Workshop on Signal Processing Systems (SiPS)}, 
  title={Pushing the Limits of Energy Efficiency for Non-Binary LDPC Decoders on GPUs and FPGAs}, 
  year={2020},
  volume={},
  number={},
  pages={1-6},
  doi={10.1109/SiPS50750.2020.9195258}}

@ARTICLE{attack,
  title    = "Continuous-variable protocol for oblivious transfer in the
              noisy-storage model",
  author   = "Furrer, Fabian and Gehring, Tobias and Schaffner, Christian and
              Pacher, Christoph and Schnabel, Roman and Wehner, Stephanie",
  journal  = "Nature Communications",
  volume   =  9,
  number   =  1,
  pages    = "1450",
  month    =  apr,
  year     =  2018
}

@article{OAM,
author = {Dotan Halevi and Boaz Lubotzky and Kfir Sulimany and Eric G. Bowes and Jennifer A. Hollingsworth and Yaron Bromberg and Ronen Rapaport},
journal = {Optica Quantum},
number = {5},
pages = {351--357},
publisher = {Optica Publishing Group},
title = {High-dimensional quantum key distribution using orbital angular momentum of single photons from a colloidal quantum dot at room temperature},
volume = {2},
month = {Oct},
year = {2024},
url = {https://opg.optica.org/opticaq/abstract.cfm?URI=opticaq-2-5-351},
doi = {10.1364/OPTICAQ.528214},
}

@article{timebin1,
author = {Andrew Mueller and Samantha I. Davis and Boris Korzh and Raju Valivarthi and Andrew D. Beyer and Rahaf Youssef and Neil Sinclair and Cristi\'{a}n Pe\~{n}a and Matthew D. Shaw and Maria Spiropulu},
journal = {Optica Quantum},
number = {2},
pages = {64--71},
publisher = {Optica Publishing Group},
title = {High-rate multiplexed entanglement source based on time-bin qubits for advanced quantum networks},
volume = {2},
month = {Apr},
year = {2024},
url = {https://opg.optica.org/opticaq/abstract.cfm?URI=opticaq-2-2-64},
doi = {10.1364/OPTICAQ.509335},
}

@ARTICLE{timebin2,
  title    = "Time-bin encoded quantum key distribution over 120 km with a
              telecom quantum dot source",
  author   = "Wang, Jipeng and Hanel, Joscha and Jiang, Zenghui and Joos,
              Raphael and Jetter, Michael and Rugeramigabo, Eddy Patrick and
              Portalupi, Simone Luca and Michler, Peter and Cao, Xiao-Yu and
              Yin, Hua-Lei and Shan, Lei and Yang, Jingzhong and Zopf, Michael
              and Ding, Fei",
  journal  = "Light: Science \& Applications",
  volume   =  15,
  number   =  1,
  pages    = "126",
  month    =  feb,
  year     =  2026
}

@article{
MZI,
author = {Jacques Carolan  and Christopher Harrold  and Chris Sparrow  and Enrique Martín-López  and Nicholas J. Russell  and Joshua W. Silverstone  and Peter J. Shadbolt  and Nobuyuki Matsuda  and Manabu Oguma  and Mikitaka Itoh  and Graham D. Marshall  and Mark G. Thompson  and Jonathan C. F. Matthews  and Toshikazu Hashimoto  and Jeremy L. O’Brien  and Anthony Laing },
title = {Universal linear optics},
journal = {Science},
volume = {349},
number = {6249},
pages = {711-716},
year = {2015},
doi = {10.1126/science.aab3642},
URL = {https://www.science.org/doi/abs/10.1126/science.aab3642},
eprint = {https://www.science.org/doi/pdf/10.1126/science.aab3642}}

@ARTICLE{snspd,
  title    = "Fast single-photon detectors and real-time key distillation
              enable high secret-key-rate quantum key distribution systems",
  author   = "Gr{\"u}nenfelder, Fadri and Boaron, Alberto and Resta, Giovanni V
              and Perrenoud, Matthieu and Rusca, Davide and Barreiro, Claudio
              and Houlmann, Rapha{\"e}l and Sax, Rebecka and Stasi, Lorenzo and
              El-Khoury, Sylvain and H{\"a}nggi, Esther and Bosshard, Nico and
              Bussi{\`e}res, F{\'e}lix and Zbinden, Hugo",
  journal  = "Nature Photonics",
  volume   =  17,
  number   =  5,
  pages    = "422--426",
  month    =  may,
  year     =  2023
}

@phdthesis{vyas:tel,
  TITLE = {{Quantum cryptography in a hybrid security model}},
  AUTHOR = {Vyas, Nilesh},
  URL = {https://theses.hal.science/tel-03634698},
  NUMBER = {2021IPPAT049},
  SCHOOL = {{Institut Polytechnique de Paris}},
  YEAR = {2021},
  MONTH = Dec,
  TYPE = {Theses},
  HAL_ID = {tel-03634698},
  HAL_VERSION = {v1},
}

@article{NPJ16,
   title={Practical challenges in quantum key distribution},
   volume={2},
   ISSN={2056-6387},
   url={http://dx.doi.org/10.1038/npjqi.2016.25},
   DOI={10.1038/npjqi.2016.25},
   number={1},
   journal={npj Quantum Information},
   publisher={Springer Science and Business Media LLC},
   author={Diamanti, Eleni and Lo, Hoi-Kwong and Qi, Bing and Yuan, Zhiliang},
   year={2016},
   month=nov }

@misc{RennerPhD,
      title={Security of Quantum Key Distribution}, 
      author={Renato Renner},
      year={2006},
      eprint={quant-ph/0512258},
      archivePrefix={arXiv},
      primaryClass={quant-ph},
      url={https://arxiv.org/abs/quant-ph/0512258}, 
}

@article{PLOB,
   title={Fundamental limits of repeaterless quantum communications},
   volume={8},
   ISSN={2041-1723},
   url={http://dx.doi.org/10.1038/ncomms15043},
   DOI={10.1038/ncomms15043},
   number={1},
   journal={Nature Communications},
   publisher={Springer Science and Business Media LLC},
   author={Pirandola, Stefano and Laurenza, Riccardo and Ottaviani, Carlo and Banchi, Leonardo},
   year={2017},
   month=apr }

@article{TRE,
author = {Unruh, Dominique},
title = {Revocable Quantum Timed-Release Encryption},
year = {2015},
issue_date = {December 2015},
publisher = {Association for Computing Machinery},
address = {New York, NY, USA},
volume = {62},
number = {6},
issn = {0004-5411},
url = {https://doi.org/10.1145/2817206},
doi = {10.1145/2817206},
journal = {J. ACM},
month = dec,
articleno = {49},
numpages = {76}
}

@misc{Unr06,
author = "Unruh, Dominique",
title = "Protocol Composition and Complexity",
year = 2007,
howpublished = "Excellent Computer Science Dissertations 2006",
publisher = "Gesellschaft für Informatik",
address = "Bonn",
pissn = "1617-5468",
isbn = "978-3-88579-411-0",
pages = "189--198",
}

@article{NoisyStorage,
   title={Cryptography from Noisy Storage},
   volume={100},
   ISSN={1079-7114},
   url={http://dx.doi.org/10.1103/PhysRevLett.100.220502},
   DOI={10.1103/physrevlett.100.220502},
   number={22},
   journal={Physical Review Letters},
   publisher={American Physical Society (APS)},
   author={Wehner, Stephanie and Schaffner, Christian and Terhal, Barbara M.},
   year={2008},
   month=jun }

@article{QDLDV,
   title={Quantum-Locked Key Distribution at Nearly the Classical Capacity Rate},
   volume={113},
   ISSN={1079-7114},
   url={http://dx.doi.org/10.1103/PhysRevLett.113.160502},
   DOI={10.1103/physrevlett.113.160502},
   number={16},
   journal={Physical Review Letters},
   publisher={American Physical Society (APS)},
   author={Lupo, Cosmo and Lloyd, Seth},
   year={2014},
   month=oct }

@article{QDLCV,
   title={Continuous-variable quantum enigma machines for long-distance key distribution},
   volume={92},
   ISSN={1094-1622},
   url={http://dx.doi.org/10.1103/PhysRevA.92.062312},
   DOI={10.1103/physreva.92.062312},
   number={6},
   journal={Physical Review A},
   publisher={American Physical Society (APS)},
   author={Lupo, Cosmo and Lloyd, Seth},
   year={2015},
   month=dec }

@Article{CosmoLupo,
AUTHOR = {Lupo, Cosmo},
TITLE = {Quantum Data Locking for Secure Communication against an Eavesdropper with Time-Limited Storage},
JOURNAL = {Entropy},
VOLUME = {17},
YEAR = {2015},
NUMBER = {5},
PAGES = {3194--3204},
URL = {https://www.mdpi.com/1099-4300/17/5/3194},
ISSN = {1099-4300},
DOI = {10.3390/e17053194}
}

@article{EC,
title = {Universal classes of hash functions},
journal = {Journal of Computer and System Sciences},
volume = {18},
number = {2},
pages = {143-154},
year = {1979},
issn = {0022-0000},
doi = {https://doi.org/10.1016/0022-0000(79)90044-8},
url = {https://www.sciencedirect.com/science/article/pii/0022000079900448},
author = {J.Lawrence Carter and Mark N. Wegman}
}

@Article{Acharya2025,
author={GoogleQuantumAI and Collaborators},
title={Quantum error correction below the surface code threshold},
journal={Nature},
year={2025},
month={Feb},
day={01},
volume={638},
number={8052},
pages={920-926},
issn={1476-4687},
doi={10.1038/s41586-024-08449-y},
url={https://doi.org/10.1038/s41586-024-08449-y}
}

@INPROCEEDINGS{Buhrman_2012,
  author={Buhrman, Harry and Regev, Oded and Scarpa, Giannicola and de Wolf, Ronald},
  booktitle={2011 IEEE 26th Annual Conference on Computational Complexity}, 
  title={Near-Optimal and Explicit Bell Inequality Violations}, 
  year={2011},
  volume={},
  number={},
  pages={157-166},
  doi={10.1109/CCC.2011.30}}

@Article{Mueller2024,
author={Mueller, Ronny
and Ribezzo, Domenico
and Zahidy, Mujtaba
and Oxenl{\o}we, Leif Katsuo
and Bacco, Davide
and Forchhammer, S{\o}ren},
title={Efficient information reconciliation for high-dimensional quantum key distribution},
journal={Quantum Information Processing},
year={2024},
month={May},
day={17},
volume={23},
number={5},
pages={195},
issn={1573-1332},
doi={10.1007/s11128-024-04395-w},
url={https://doi.org/10.1007/s11128-024-04395-w}
}

@article{HMQCT,
  doi = {10.22331/q-2025-09-24-1862},
  url = {https://doi.org/10.22331/q-2025-09-24-1862},
  title = {Hybrid {Q}uantum {C}ryptography from {C}ommunication {C}omplexity},
  author = {Mazzoncini, Francesco and Bauer, Balthazar and Brown, Peter and All{\'{e}}aume, Romain},
  journal = {{Quantum}},
  issn = {2521-327X},
  publisher = {{Verein zur F{\"{o}}rderung des Open Access Publizierens in den Quantenwissenschaften}},
  volume = {9},
  pages = {1862},
  month = sep,
  year = {2025}
}

@article{PNS,
  title = {Limitations on Practical Quantum Cryptography},
  author = {Brassard, Gilles and L\"utkenhaus, Norbert and Mor, Tal and Sanders, Barry C.},
  journal = {Phys. Rev. Lett.},
  volume = {85},
  issue = {6},
  pages = {1330--1333},
  numpages = {0},
  year = {2000},
  month = {Aug},
  publisher = {American Physical Society},
  doi = {10.1103/PhysRevLett.85.1330},
  url = {https://link.aps.org/doi/10.1103/PhysRevLett.85.1330}
}

@misc{khot2013,
      title={The Unique Games Conjecture, Integrality Gap for Cut Problems and Embeddability of Negative Type Metrics into $\ell_1$}, 
      author={Subhash A. Khot and Nisheeth K. Vishnoi},
      year={2013},
      eprint={1305.4581},
      archivePrefix={arXiv},
      primaryClass={cs.CC},
      url={https://arxiv.org/abs/1305.4581}, 
}

@inproceedings{GoldreichLevin1989,
  author    = {Oded Goldreich and Leonid A. Levin},
  title     = {A Hard-Core Predicate for all One-Way Functions},
  booktitle = {Proceedings of the 21st Annual ACM Symposium on Theory of Computing (STOC)},
  year      = {1989},
  pages     = {25--32},
  publisher = {ACM},
  doi       = {10.1145/73007.73010},
  url       = {https://dl.acm.org/doi/10.1145/73007.73010}
}

@article{Beckner1975InequalitiesIF,
  title={Inequalities in Fourier analysis},
  author={William Beckner},
  journal={Annals of Mathematics},
  year={1975},
  volume={102},
  pages={159--182}
}

@article{Bonami1970,
  title   = {\'Etude des coefficients de Fourier des fonctions de $L^p(G)$},
  author  = {Bonami, Aline},
  journal = {Annales de l'Institut Fourier},
  volume  = {20},
  number  = {2},
  pages   = {335--402},
  year    = {1970},
  doi     = {10.5802/aif.357},
  url     = {https://numdam.org}
}

@article{ldpc,
  title={Compression of binary sources with side information at the decoder using {LDPC} codes},
  author={Liveris, Athanasios D. and Xiong, Zixiang and Georghiades, Costas N.},
  journal={IEEE Communications Letters},
  volume={6},
  number={10},
  pages={440--442},
  year={2002},
  publisher={IEEE}
}

@article{slepian1973noiseless,
  title={Noiseless coding of correlated information sources},
  author={Slepian, David and Wolf, Jack Keil},
  journal={IEEE Transactions on Information Theory},
  volume={19},
  number={4},
  pages={471--480},
  year={1973},
  doi={10.1109/TIT.1973.1055037}
}

@article{BENNETT20147,
title = {Quantum cryptography: Public key distribution and coin tossing},
journal = {Theoretical Computer Science},
volume = {560},
pages = {7-11},
year = {2014},
note = {Theoretical Aspects of Quantum Cryptography – celebrating 30 years of BB84},
issn = {0304-3975},
doi = {10.1016/j.tcs.2014.05.025},
url = {https://www.sciencedirect.com/science/article/pii/S0304397514004241},
author = {Charles H. Bennett and Gilles Brassard}
}

@ARTICLE{PA,
  author={Bennett, C.H. and Brassard, G. and Crepeau, C. and Maurer, U.M.},
  journal={IEEE Transactions on Information Theory}, 
  title={Generalized privacy amplification}, 
  year={1995},
  volume={41},
  number={6},
  pages={1915-1923},
  doi={10.1109/18.476316}}

@article{decoy,
  title = {Decoy State Quantum Key Distribution},
  author = {Lo, Hoi-Kwong and Ma, Xiongfeng and Chen, Kai},
  journal = {Phys. Rev. Lett.},
  volume = {94},
  issue = {23},
  pages = {230504},
  numpages = {4},
  year = {2005},
  month = {Jun},
  publisher = {American Physical Society},
  doi = {10.1103/PhysRevLett.94.230504},
  url = {https://link.aps.org/doi/10.1103/PhysRevLett.94.230504}
}

@article{Lucamarini_2018,
   title={Overcoming the rate–distance limit of quantum key distribution without quantum repeaters},
   volume={557},
   ISSN={1476-4687},
   url={http://dx.doi.org/10.1038/s41586-018-0066-6},
   DOI={10.1038/s41586-018-0066-6},
   number={7705},
   journal={Nature},
   publisher={Springer Science and Business Media LLC},
   author={Lucamarini, M. and Yuan, Z. L. and Dynes, J. F. and Shields, A. J.},
   year={2018},
   month=May, pages={400–403} }

@misc{everlasting,
      author = {Dominique Unruh},
      title = {Everlasting Multi-Party Computation},
      howpublished = {Cryptology {ePrint} Archive, Paper 2012/177},
      year = {2012},
      doi = {10.1007/978-3-642-40084-1_22},
      url = {https://eprint.iacr.org/2012/177}
}

@misc{vyas2020,
      title={Everlasting secure key agreement from a quantum computational hybrid security model},
      author={Nilesh Vyas and Romain All{\'e}aume},
      year={2026},
      eprint={2004.10173v2},
      archivePrefix={arXiv},
      primaryClass={quant-ph},
      howpublished={arXiv:2004.10173v2},
      url={https://arxiv.org/abs/2004.10173v2}
}

@article{AhlswedeCsiszarSource,
 author={Rudolf Ahlswede and Imre Csisz{\'a}r},
 title={Common randomness in information theory and cryptography---Part {I}: Secret sharing},
 journal={IEEE Transactions on Information Theory}, volume={39}, number={4},
 pages={1121--1132}, year={1993}, doi={10.1109/18.243431}
}

@article{DevetakWinterSource,
 author={Igor Devetak and Andreas Winter},
 title={Distillation of secret key and entanglement from quantum states},
 journal={Proceedings of the Royal Society A}, volume={461},
 pages={207--235}, year={2005}, doi={10.1098/rspa.2004.1372}
}

@article{HayashiSource2011,
 author={Masahito Hayashi},
 title={Exponential decreasing rate of leaked information in universal random privacy amplification},
 journal={IEEE Transactions on Information Theory}, volume={57}, number={6},
 pages={3989--4001}, year={2011}, doi={10.1109/TIT.2011.2110950}
}

@article{KoenigRennerSchaffner2009,
 author={Robert K{\"o}nig and Renato Renner and Christian Schaffner},
 title={The operational meaning of min- and max-entropy},
 journal={IEEE Transactions on Information Theory}, volume={55}, number={9},
 pages={4337--4347}, year={2009}, doi={10.1109/TIT.2009.2025545}
}

@article{TomamichelSchaffnerSmithRenner2011,
 author={Marco Tomamichel and Christian Schaffner and Adam Smith and Renato Renner},
 title={Leftover hashing against quantum side information},
 journal={IEEE Transactions on Information Theory}, volume={57}, number={8},
 pages={5524--5535}, year={2011}, doi={10.1109/TIT.2011.2158473}
}

@article{DeclercqFossorier2007,
 author={David Declercq and Marc Fossorier},
 title={Decoding algorithms for nonbinary {LDPC} codes over {GF}$(q)$},
 journal={IEEE Transactions on Communications}, volume={55}, number={4},
 pages={633--643}, year={2007}, doi={10.1109/TCOMM.2007.894088}
}

\appendix

\section{The Bonami--Beckner Hypercontractive Inequality}
\label{app:bonami_beckner}

For $f:\{0,1\}^d\to\mathbb R$, define the $L_p$-norm under the uniform measure as
\begin{equation}
\norm f_p=(\E|f|^p)^{1/p}.
\end{equation}
Let $T_\vartheta$ be the Boolean noise operator that flips each input bit independently with probability $(1-\vartheta)/2$. The Bonami--Beckner inequality \cite{Bonami1970,Beckner1975InequalitiesIF} states that
\begin{equation}
\label{eq:bonami_beckner}
\norm{T_\vartheta f}_q\leq\norm f_p
\end{equation}
for all $1<p\leq q$ and $\vartheta\leq\sqrt{(p-1)/(q-1)}$, with the endpoint cases following by continuity. A standard consequence is that any real multilinear polynomial $h$ on $\{-1,1\}^d$ of Fourier degree at most $m$ satisfies
\begin{equation}
\norm h_q\leq(q-1)^{m/2}\norm h_2,
\qquad q\geq2.
\end{equation}

To apply this bound to Eve's pre-disclosure measurement, decompose a POVM effect $M$ into rank-one operators as $M=\sum_j\ketbra{v_j}{v_j}$. Each amplitude
\begin{equation}
\braket{v_j|\psi_a^{\otimes m}}
=
n^{-m/2}
\sum_{i_1,\ldots,i_m}
\overline{(v_j)_{i_1\cdots i_m}}
(-1)^{a_{i_1}+\cdots+a_{i_m}}
\end{equation}
is a multilinear polynomial of degree at most $m$ in the signs $(-1)^{a_i}$, since repeated indices cancel modulo two. Separating real and imaginary parts expresses the measurement response function as a sum of squares of real degree-at-most-$m$ polynomials $h_j$:
\begin{equation}
f(a)
=
\bra{\psi_a}^{\otimes m}M\ket{\psi_a}^{\otimes m}
=
\sum_jh_j(a)^2.
\end{equation}
For any $r\geq1$, applying Minkowski's inequality and the polynomial hypercontractivity bound gives
\begin{align}
\norm f_r
&\leq\sum_j\norm{h_j^2}_r
=\sum_j\norm{h_j}_{2r}^2
\nonumber\\
&\leq
(2r-1)^m
\sum_j\norm{h_j}_2^2
\nonumber\\
&=
(2r-1)^m\E f.
\end{align}
Combining this estimate with Eq.~\eqref{eq:bonami_beckner} at $r=1+\vartheta^2(p-1)$ establishes Eq.~\eqref{eq:moment_likelihood}. Note that the factor $m$ reflects the degree of the amplitude polynomials $h_j$, whereas the likelihood $f$ itself has degree at most $2m$; keeping this distinction yields the constants in the bound.

For any nonnegative function $g$ with mean $\mu>0$, the logarithmic derivative of $\norm g_p$ at $p=1$ is
\begin{equation}
\left.
\frac{d}{dp}\ln\norm g_p
\right|_{p=1}
=
\frac{\E[g\ln g]-\mu\ln\mu}{\mu}.
\end{equation}
Because both sides of Eq.~\eqref{eq:moment_likelihood} agree at $p=1$, taking the right derivative yields $\Ent(g)\leq2m\vartheta^2\mu$, with outcomes of mean $\mu=0$ contributing zero to the mutual information. For completeness, we note that while the classical Khot--Vishnoi game obeys
\begin{equation}
\label{eq:kv_classic}
P_{\mathrm{win}}^{\mathrm{classical}}
\leq n^{-\eta/(1-\eta)},
\end{equation}
the proof above derives Eve's cryptographic guessing and information bounds directly from the physical state ensemble rather than from this nonlocal game value.

\paragraph*{An explicit measurement check.}

To verify compatibility with concrete adversarial strategies, fix a nonzero shift $v\in\F_2^k$ and pair optical modes $x$ and $x\oplus v$. Measuring a single photon in the pairwise plus/minus basis reveals $A_x\oplus A_{x\oplus v}$, which—once $Y$ is disclosed—provides one linear parity of the Hadamard label through a binary symmetric channel with crossover probability
\begin{equation}
p_{\mathrm{pair}}=2\eta(1-\eta).
\end{equation}
This explicit measurement yields the lower bounds
\begin{equation}
I(B;K|Y)\geq1-h_2(p_{\mathrm{pair}}),
\qquad
P_{\mathrm{guess}}(B|K,Y)
\geq\frac{1+\vartheta^2}{n},
\end{equation}
both of which are consistent with the upper bounds of Theorem~\ref{thm:main_security_bound}. Because repeated copies share the same noise realization $z$, parity errors obtained from measuring multiple copies are generally correlated rather than independent.

\section{Non-Binary LDPC Codes for Slepian--Wolf
Reconciliation}
\label{app:ldpc}

Information reconciliation operates over the sifted block $\mathbf{B} \in \F_n^N$ of $N$ raw-key symbols drawn from the finite field $\F_n$. To compress and reconcile this block, Alice and Bob share a sparse parity-check matrix
\begin{equation}
H_{\mathrm{PC}}\in\F_n^{r\times N}
\end{equation}
with non-zero entries defined over $\F_n$, where $r$ denotes the number of parity-check symbols.

\paragraph*{1. Syndrome generation.}

Once the $N$ accepted key positions are identified, Alice computes a base syndrome of length $r_{\mathrm{base}}$ symbols over $\F_n$:
\begin{equation}
S_{\mathrm{base}}=H_{\mathrm{PC}}\mathbf B,
\end{equation}
where $H_{\mathrm{PC}} \in \F_n^{r_{\mathrm{base}} \times N}$. Each syndrome symbol in $\F_n$ requires $\log_2 n$ bits, yielding an initial classical leakage of $r_{\mathrm{base}}\log_2 n$ bits, with any supplemental parity checks contributing proportionally to the total transcript length.

\paragraph*{2. Decoding.}

Bob uses belief propagation on the Tanner graph of $H_{\mathrm{PC}}$ to approximate the posterior symbol marginals given the syndrome and his detection records. For an i.i.d.\ accepted source, a soft-decision decoder initializes the variable node for round $j$ with weights proportional to
\begin{equation}
P(R_j\mid B_j=b,Y_j,D_j=1)\,P(B_j=b\mid Y_j,D_j=1),
\qquad b\in\F_n.
\end{equation}
The prior is uniform in the independent-erasure reference, in which case weights are proportional to the likelihood alone. An observation-dependent accepted source requires the corresponding conditional prior.
Alternatively, for a hard-decision decoder initialized with a tentative block $\widetilde{\mathbf B} \in \F_n^N$, Bob evaluates the syndrome difference
\begin{equation}
S_e
=
H_{\mathrm{PC}}\widetilde{\mathbf B}
-
S_{\mathrm{base}}
=
H_{\mathrm{PC}}\mathbf E,
\end{equation}
and executes message passing to estimate the most likely error vector $\mathbf E=\widetilde{\mathbf B}-\mathbf B$ over $\F_n$.

\paragraph*{3. Verification.}

Following belief-propagation decoding, Alice and Bob verify key agreement by applying a two-universal hash function parameterized by an independent public random seed. Transmitting a $t_{\mathrm{ver}}$-bit verification tag ensures that any residual decoding mismatch passes undetected with probability at most $2^{-t_{\mathrm{ver}}}$, while adding $t_{\mathrm{ver}}$ bits to the classical leakage budget $L_{\mathrm{leak}}$.

\paragraph*{4. Rate adaptation and timing.}

Because syndrome generation occurs after sifting and the protected timelock interval has elapsed, Alice and Bob can execute rate-adaptive reconciliation interactively over an authenticated public channel \cite{Mueller2024}. If decoding with $S_{\mathrm{base}}$ fails to converge, Alice transmits up to $r_{\mathrm{adapt}}$ supplemental parity-check symbols until decoding succeeds or a predefined leakage threshold is reached, aborting the session if verification fails or the resulting privacy-amplification key length is nonpositive.

The asymptotic benchmark models the reconciliation cost for $N$
accepted symbols as $N f_{\mathrm{EC}}H(B|R,Y,D=1)$,
where $f_{\mathrm{EC}}\geq 1$. For a finite block, Alice and Bob
set the transcript cap in Eq.~\eqref{eq:syndrome_leakage_c2}
before transmission. The adaptive decoder may request further
parity symbols within this budget. If another request and reply
would exceed the budget, the parties abort. The finite-key
length in Eq.~\eqref{eq:final_finite_key_rate} accounts for
the full transcript cap.

\section{Quantitative Bounds on Adversarial
Fault-Tolerant Coherence Extension}
\label{app:QEC_bounds}

This appendix provides an illustrative hardware resource estimate for fault-tolerant quantum storage; it is intended as a physical benchmark and does not prove the replacement-channel assumption of Definition~\ref{full-decoherence}.

Suppose a logical qubit encoded in a surface code of distance $d$ experiences a per-cycle logical failure probability modeled by
\begin{equation}
\epsilon_{\mathrm L}
\approx
C
\left(
\frac{\epsilon_{\mathrm{phys}}}
{\epsilon_{\mathrm{th}}}
\right)^{(d+1)/2},
\end{equation}
where the prefactor $C$ and threshold $\epsilon_{\mathrm{th}}$ depend on the physical noise model and decoder. Although recent threshold experiments motivate scaling models of this form \cite{Acharya2025}, the numerical constants below are illustrative. Over a protected interval of duration $t_{\mathrm{comp}}$ with syndrome-extraction cycle time $\tau_{\mathrm{syn}}$, the number of error-correction cycles is $N_{\mathrm{cycles}} = t_{\mathrm{comp}}/\tau_{\mathrm{syn}}$. For a register of $q_{\mathrm L}$ logical qubits, a union bound gives a total register failure probability of $P_{\mathrm{fail}} \lesssim q_{\mathrm L} N_{\mathrm{cycles}} \epsilon_{\mathrm L}$, leading to the sufficient condition
\begin{equation}
q_{\mathrm L}
\frac{t_{\mathrm{comp}}}{\tau_{\mathrm{syn}}}
C
\left(
\frac{\epsilon_{\mathrm{phys}}}
{\epsilon_{\mathrm{th}}}
\right)^{(d+1)/2}
\leq
\delta_{\mathrm{QEC}}.
\end{equation}
For $\epsilon_{\mathrm{phys}}<\epsilon_{\mathrm{th}}$, solving for the code distance yields
\begin{equation}
d\geq
\frac{
2\ln\!\left[
\delta_{\mathrm{QEC}}\tau_{\mathrm{syn}}
/
(q_{\mathrm L}Ct_{\mathrm{comp}})
\right]
}{
\ln(
\epsilon_{\mathrm{phys}}/\epsilon_{\mathrm{th}}
)
}
-1,
\end{equation}
from which the smallest odd integer distance is selected.

An uncompressed representation of $m$ copies of an $n$-dimensional state requires $q_{\mathrm L}=m\log_2 n$ logical qubits. Taking $n=64$ and $m=4$ ($q_{\mathrm L}=24$) with illustrative hardware parameters
\begin{equation}
C=0.03,\qquad
\epsilon_{\mathrm{phys}}=10^{-4},\qquad
\epsilon_{\mathrm{th}}=10^{-2},
\end{equation}
\begin{equation}
t_{\mathrm{comp}}=3600\ \mathrm{s},
\qquad
\tau_{\mathrm{syn}}=1\ \mu\mathrm{s},
\end{equation}
gives an estimated register failure probability of $2.592\times10^{-9}$ at $d=17$ and $2.592\times10^{-11}$ at $d=19$. Satisfying the target $\delta_{\mathrm{QEC}}=10^{-9}$ therefore requires $d=19$. At $2d^2-1$ physical qubits per logical qubit, the storage register alone requires
\begin{equation}
N_{\mathrm{phys}}
\approx
24(2\times19^2-1)
=
17\,304
\end{equation}
physical qubits. While compressing the phase-state ensemble could reduce the logical qubit count, control electronics and real-time syndrome decoding introduce additional overhead. Moreover, bounding a logical failure probability does not directly yield a diamond-norm distance to a replacement channel—closeness to the identity and closeness to $\mathcal{F}$ are distinct channel properties—so this estimate neither proves that coherent storage is impossible nor establishes Eq.~\eqref{decoherence}.

\section{Finite-Key Statistical Derivations}
\label{app:finite_key}

\paragraph*{1. Receiver-error estimation.}

Under the i.i.d.\ receiver model, let $e_{\mathrm{emp}}$ denote the observed symbol error frequency across $N_{\mathrm{test}}$ independently sampled test rounds. By a one-sided Hoeffding bound, the underlying channel error parameter satisfies
\begin{equation}
e\leq e_{\mathrm{emp}}+
\sqrt{
\frac{\ln(1/\epsilon_{\mathrm{PE}})}
{2N_{\mathrm{test}}}
}
\end{equation}
except with failure probability at most $\epsilon_{\mathrm{PE}}$. This bound estimates the honest receiver error parameter for reconciliation sizing rather than Eve's side information; for correlated finite populations under general coherent attacks, estimating the error frequency on the remaining block requires a sampling-without-replacement inequality instead of the i.i.d.\ Hoeffding formula. Given an upper bound $e\leq e_U$, a conservative Fano entropy estimate is
\begin{equation}
H_n\!\left(
\min\{e_U,1-1/n\}
\right),
\end{equation}
where clipping at $1-1/n$ accounts for the maximum of $H_n$.

\paragraph*{2. Blockwise min-entropy.}

For a fixed $N$-element subset, the block polynomial argument gives $P_{\mathrm{guess}}\leq2^{-Nh_{\mathrm{HC}}}$. Theorem~\ref{thm:selection} extends this bound to an adversarially chosen subset of $T$ emissions by summing over its possible index sets. The subnormalized pass-state entropy is
\[
H_{\min}(B_J\mid K,Y^T,J,S)_{\rho^\Omega}
\geq Nh_{\mathrm{HC}}-\log_2|\mathcal J|-L_{\mathrm{leak}}.
\]
The family $\mathcal J$ includes every possible retained set. If the remaining transcript includes test indices chosen conditionally on acceptance, their possible values and disclosed data are included in $L_{\mathrm{leak}}$, unless independence is proved. Adaptive request, stopping, and verification messages are accounted for in the same way. The number of source emissions $T$ is fixed in advance; open-ended stopping requires a separate transcript bound.

\paragraph*{3. Privacy amplification.}

For the subnormalized pass state, two-universal hashing with an independent seed bounds the abort-weighted secrecy distance by
\[
\frac12\sqrt{2^{\ell+\log_2|\mathcal J|+L_{\mathrm{leak}}-Nh_{\mathrm{HC}}}}.
\]
This proves Eq.~\eqref{eq:final_finite_key_rate}. The selection index is charged through $\log_2|\mathcal J|$ and is not charged again in $L_{\mathrm{leak}}$. Other disclosures are charged once. Storage and delayed-access errors apply to the full $T$-round execution and enter Eq.~\eqref{smooth}. For a fixed reference ensemble with independent selection, the selection term vanishes.

\section{Scaling Analysis of Time-Bin Multiplexed
High-Dimensional Receivers}
\label{app:receiver_scaling}

A time-bin implementation can replace an $n$-detector spatial array with a small number of physical detectors and a sequence of time-resolved detection gates, provided the optical circuit realizes the phase mask $D_y$ and Walsh--Hadamard transform $W_n$ while maintaining phase coherence across all $n$ bins. For an illustrative binary-tree receiver comprising $\log_2 n$ switching stages with per-stage transmittance $\eta_{\mathrm{sw}}$, the optical tree efficiency scales as
\begin{equation}
\eta_{\mathrm{tree}}
=
(\eta_{\mathrm{sw}})^{\log_2 n}
=
n^{\log_2\eta_{\mathrm{sw}}},
\end{equation}
giving a total photon-detection efficiency of
\begin{equation}
\eta_{\mathrm{sys}}
=
10^{-\alpha L_{\mathrm{fib}}/10}
\eta_{\mathrm{tree}}
\eta_{\mathrm{det}}.
\end{equation}

When a logical frame spans $n$ independent detector gates with per-gate dark-count probability $p_d$, the aggregate dark-event probability per frame is
\begin{equation}
P_{\mathrm{dark}}
=
1-(1-p_d)^n
\simeq np_d,
\end{equation}
scaling linearly with the number of gates. For a mean input photon number $\mu$, the ratio of expected signal counts to dark counts evaluates to
\begin{equation}
\mathrm{SNR}
\simeq
\frac{\mu\eta_{\mathrm{sys}}}
{np_d},
\end{equation}
whose inverse scales as $n^{1-\log_2\eta_{\mathrm{sw}}}$ due to the combined effect of linear gate accumulation and stage insertion loss (rather than super-linear growth in the dark-count rate itself). As a concrete detection benchmark, setting $n=64$, $\mu=4$, $\eta_{\mathrm{sw}}=0.95$, $L_{\mathrm{fib}}=100\ \mathrm{km}$, $\alpha=0.2\ \mathrm{dB/km}$, $p_d=10^{-7}$, and $\eta_{\mathrm{det}}=1$ yields $\mathrm{SNR} \approx 4.6\times10^3$ ($36.6\ \mathrm{dB}$); this figure characterizes raw signal-to-noise performance rather than certified secrecy. Finally, because an $n$-bin frame with bin width $\tau_{\mathrm{bin}}$ occupies at least $n\tau_{\mathrm{bin}}$ prior to switching and guard intervals, converting throughput from bits per logical block to bits per second requires dividing by the full frame duration.

\section{Goldreich--Levin Parities and
Khot--Vishnoi Encoding}
\label{app:nogo_gl_reduction}

This appendix analyzes the error propagation inherent in extracting a single bit per round via a random binary parity, motivating the use of large-alphabet reconciliation.

Let Alice's target vector be $b^*\in Y$, and let Bob's hard-decision vector be
\begin{equation}
b_{\mathrm{out}}=b^*\oplus h,
\end{equation}
where $h\in\{0,1\}^n$ is the error vector. Alice and Bob form parity bits using a uniformly random public string $r\xleftarrow{\$}\{0,1\}^n$ sampled independently of the measurement.
Defining the target and output parity bits as
\begin{equation}
U=b^*\cdot r\pmod2,
\qquad
\widehat U=b_{\mathrm{out}}\cdot r\pmod2,
\end{equation}
the parity error evaluates to
\begin{equation}
\label{eq:gl_error}
\widehat U\oplus U=h\cdot r\pmod2.
\end{equation}
Because $r$ is uniformly distributed, the inner product $h\cdot r\pmod 2$ is $1$ with probability $1/2$ for every nonzero error vector $h$. Averaged over the public parity choice, the bit error rate is half the symbol error rate,
\begin{equation}
e_{\mathrm{GL}}
=
\frac12
\Pr[b_{\mathrm{out}}\neq b^*].
\end{equation}

Although random parity extraction—as in Goldreich--Levin hard-core predicates \cite{GoldreichLevin1989}—can still retain positive binary mutual information, it discards the structure of the channel noise. Because any erroneous coset outcome differs from the target by a nonzero Hadamard codeword of Hamming weight $n/2$, taking an independent parity flattens all symbol errors into uniform bit flips. Reconciling directly over $\F_n$ avoids this loss, preserving the full raw-key alphabet and multinomial detector likelihoods for the Slepian--Wolf decoder.

\end{document}